\documentclass[draft]{agujournal2019}
\usepackage{xurl}
\usepackage{microtype}
\usepackage{lineno}
\usepackage{soul}
\usepackage{amssymb}
\usepackage{amsmath}   %
\DeclareUnicodeCharacter{03B2}{\ensuremath{\beta}}
\newcommand{\rev}[1]{{#1}}
\newenvironment{revenv}{\par}{\par}

\makeatletter
\AtBeginDocument{%
  \providecommand{\citep}{\cite}%
  \providecommand{\citet}{\citeA}%
}
\makeatother

\let\linenumbers\relax
\nolinenumbers

\journalname{Journal of Geophysical Research: Space Physics}

\begin{document}

\title{Electron Entropy Decrease and Sub-Adiabatic Heating at Weak Interplanetary Shocks}

\authors{Lucas Colomban\affil{1,2}, Oleksiy V. Agapitov\affil{1,3}, Vladimir Krasnoselskikh\affil{4}, Kyung-Eun Choi\affil{1}, Andrii Voshchepynets\affil{5,1}, Forrest S. Mozer\affil{1}, Richard Sydora\affil{6}, Immanuel Christopher Jebaraj\affil{7} , Martin Lindberg\affil{8}, Vadim Roytershteyn\affil{9} }
\affiliation{1}{Space Sciences Laboratory, University of California Berkeley, Berkeley, CA, USA}
\affiliation{2}{Centre Borelli , ENS Paris-Saclay , Universite Paris-Saclay , CNRS, Gif-sur-Yvette, France}
\affiliation{3}{Astronomy and Space Physics Department, National Taras Shevchenko University of Kyiv, Kyiv, Ukraine}
\affiliation{4}{LPC2E, CNRS/University of Orléans/CNES, 3A avenue de la Recherche Scientifique, Orléans, France}
\affiliation{5}{Department of System Analysis and Optimization Theory, Uzhhorod National University, Uzhhorod, Ukraine}
\affiliation{6}{Department of Physics, University of Alberta, Edmonton, Canada}
\affiliation{7}{Department of Physics and Astronomy, University of Turku, 20500 Turku, Finland}
\affiliation{8}{Department of Physics and Astronomy, Queen Mary University of London, London E1 4NS, UK}
\affiliation{9}{Space Science Institute, Boulder, CO 80301, USA}

\correspondingauthor{Lucas Colomban}{lucas.colomban@berkeley.edu}

\begin{keypoints}
\item \rev{We show statistically for the first time that electron entropy per particle mostly decreases at weak interplanetary shocks}
\item \rev{The decrease is linked to sub-adiabatic heating; electron reflection and acceleration at the shock can explain part of it}
\item \rev{Entropy flux appears conserved at weak interplanetary shocks but rises at the bow shock, possibly from nonstationary or non-1D effects}
\end{keypoints}

\begin{abstract}
\rev{Collisionless shocks are viewed as entropy-generating transitions. We present the first statistical study of electron entropy variations across weak interplanetary shocks, using Magnetospheric Multiscale (MMS) and Wind observations. For comparison, we include nine new and 22 published bow-shock crossings. Fast magnetosonic Mach numbers range from about 1 to 9. Electron entropy per particle decreases across all nine interplanetary shocks retained from MMS and most of those from Wind. At the nine new bow-shock crossings, most of which have higher Mach numbers, it mostly increases, although often within the uncertainties. Over all events, the variation is mostly negative for Mach numbers below 2 and mostly positive above 3. It also increases with the ratio of upstream ion flow energy to electron temperature (rank correlation 0.86). Neither trend is found within the MMS interplanetary shocks alone. The decrease is associated with sub-adiabatic electron heating, primarily a perpendicular-heating deficit. A simple model of magnetic reflection and acceleration by the cross-shock potential can produce either sign. For the two events tested, a decrease as large as observed also requires electrons that do not come directly from upstream, and depends on how they fill velocity space. On average, the entropy flux per electron appears conserved across interplanetary shocks, as expected for stationary, one-dimensional shocks without dissipation, but increases across Earth's bow shock, where this description is insufficient. Our observations slightly favor nonstationary and multidimensional effects, but dissipation cannot be excluded. These results provide new constraints on how electron entropy can vary across collisionless shocks.}
\end{abstract}

\section*{Plain Language Summary}
Shocks form throughout space when a fast flow of charged particles slams into a
slower one, like a sonic boom in air. In ordinary gases, collisions between
particles scramble their motion and increase disorder, a quantity physicists
call entropy, which almost always grows. But space plasmas are so thin that
collisions almost never happen, yet shocks still form, and how disorder builds
up in these ``collisionless'' shocks remains poorly understood, especially for
electrons and weak shocks. Using measurements from the MMS and Wind
spacecraft, we carried out the first statistical study of electron entropy
across weak shocks in the solar wind. Surprisingly, for the weakest shocks the
\rev{entropy of each electron, on average, decreases. These shocks heat the
electrons less than simple compression would predict. This may be partly because some electrons are reflected}
instead of passing through. \rev{At stronger shocks, entropy more often
increases.} Theory predicts that the overall flow of entropy should stay constant
when a shock is steady and one-dimensional, and \rev{our weak shocks agree with this on average.}
\rev{At Earth\textquoteright s bow shock, the flow of entropy instead increases on average}, suggesting that real shocks can be time-varying or
three-dimensional, or that hidden processes add disorder.

\section{Introduction}

\noindent Shocks decelerate and compress an incoming plasma flow while converting its bulk kinetic energy into thermal, magnetic, nonthermal, and turbulent energies \citep{stone_collisionless_1985,schwartz_energy_2022}. In space plasmas, this process occurs in the absence of frequent binary Coulomb collisions, giving rise to the concept of collisionless shocks (CSs) \citep{adlam_structure_1958,sagdeev_shock_1960}. CSs are ubiquitous in space and astrophysical plasmas. They play a major role in the interaction between the solar wind and planetary environments and are thought to be crucial for particle acceleration and cosmic-ray production \citep{axford_acceleration_1977,krymskii_regular_1977,bell_acceleration_1978,jebaraj_direct_2024,jebaraj_wave-regulated_2026}. 

The structure of a CS is governed by the mechanisms through which the incoming plasma flow redistributes and dissipates its kinetic energy in order to maintain a quasi-stationary shock transition. This energy conversion occurs mainly within the shock ramp, where nonlinear steepening is balanced by dispersive and other kinetic processes \citep{sagdeev_shock_1960,krasnoselskikh_dynamic_2013}.

These mechanisms depend strongly on both shock and plasma parameters \citep{formisano_collisionless_1985,kennel_quarter_1985}. Key parameters include the angle between the upstream magnetic field (\( \mathbf{B_0} \)) and the shock normal (\( \hat{\mathbf n} \)), denoted \( \theta_{Bn} \), as well as the plasma beta (\( \beta \)), defined as the ratio of thermal to magnetic pressure. Another critical parameter is the Mach number (\( M \)), defined as the ratio of the shock-frame upstream flow speed along the shock normal
to the relevant characteristic wave speed (Alfvén, fast, or slow magnetosonic) \citep{krasnoselskikh_dynamic_2013}. In particular, fast CSs correspond to transitions from super-fast-magnetosonic upstream flows to sub-fast-magnetosonic downstream flows. Some of these mechanisms are irreversible, and the classical picture of a shock associates the upstream region with a lower-entropy state and the downstream region with a higher-entropy state \citep{kivelson_introduction_1995}.

The concept of entropy introduced by Boltzmann provides a bridge between the microscopic and macroscopic descriptions of a system. In particular, it explains why the macroscopic evolution of a system can appear irreversible even though the underlying microscopic particle dynamics remain reversible \citep{pitaevskii_course_2017}. For an isolated collisional system, the total entropy \rev{(defined in Section~\ref{sec:theory})} increases until the system reaches thermodynamic equilibrium and the particle distributions become Maxwellian. In collisionless plasmas, where the Vlasov equation and Liouville's theorem apply, the total fine-grained entropy of an isolated system is instead conserved.

Single-spacecraft measurements, however, provide access only to the local velocity distribution function, from which the local entropy density ($s$) can be calculated. The entropy per particle, \(S=s/n\), characterizes the local particle distribution, whereas the entropy flux describes the transport of entropy through the system. 
The entropy per particle is not generally conserved and may increase or decrease across the shock as particle redistribution generates a non-convective kinetic entropy flux, even in stationary one-dimensional collisionless dynamics \citep{parks_entropy_2012,gedalin_evolution_2026}.
For a stationary, one-dimensional collisionless shock, \rev{the Vlasov equation instead requires} the entropy flux along the shock normal, \(J_{s,n}\), \rev{to be} conserved.
Equivalently, because the normal particle flux is also conserved, the conserved entropy carried per transmitted particle is \(J_{s,n}/\Gamma_n\). This flux-weighted quantity is not equal to the density-weighted local entropy per particle \(S=s/n\); the two differ by the non-convective kinetic entropy flux. A decrease in \(S\) across the shock and conservation of \(J_{s,n}\) are therefore not in conflict.
A more detailed description is provided in Section~\ref{sec:theory}.

In contrast, the classical fluid description of shocks leads to a different picture. The Rankine--Hugoniot relations are symmetric conservation laws and do not, by themselves, determine which side of the shock corresponds to the irreversible transition. The physical shock branch is generally selected by imposing an entropy condition, \(S_{\rm down} \ge S_{\rm up}\), which corresponds to the zero-thickness limit of a weakly dissipative shock layer. Once this branch is selected, the Rankine--Hugoniot relations predict a positive entropy jump across the shock. Assuming an ideal-gas equation of state, the jump of entropy per particle can be expressed analytically \citep{lindberg_electron_2022}, showing that stronger shocks, generally associated with larger Mach numbers, are expected to produce larger entropy increases.
It should nevertheless be noted that, even downstream of collisionless shocks, the asymptotic conditions predicted by the Rankine--Hugoniot relations may not be fully satisfied. In other words, the plasma may reach a stable state without necessarily achieving the final downstream thermodynamic equilibrium \citep{agapitov_energy_2023}.

In collisionless plasma theory, dissipation within the shock layer is often related to the concept of anomalous collisions, originally introduced by \citet{sagdeev_cooperative_1966} and \citet{galeev_collisionless_1976}. According to this concept, interactions between particles and waves generated by plasma instabilities can, after phase averaging or coarse graining, act as an effective collision operator analogous to the binary Coulomb collision term in an ordinary collisional shock, leading to an effective increase in the measured coarse-grained entropy. Consequently, part of the microscopic information contained in the initial particle distribution may become progressively inaccessible to finite-resolution descriptions or spacecraft measurements.  
At sufficiently high Mach numbers, particle reflection may also play an important role by generating nonthermal particle populations and driving plasma instabilities \citep{agapitov_energy_2023}.
Unlike binary collisions, however, self-consistent wave--particle interactions do not produce fine-grained entropy as long as the exact dynamics remain governed by the Vlasov equation.
However, the precise physical origin and quantitative contribution of these processes remain debated. In particular, whether anomalous dissipation alone is sufficient to explain the effective irreversibility and coarse-grained entropy generation observed at collisionless shocks remains an open question \citep{galeev_basic_1989,papadopoulos_microinstabilities_1985,park_particle--cell_2012,yang_full_2014}.

The first measurements of entropy per particle variations across the Earth's bow shock were reported by \citet{parks_entropy_2012} using Cluster and Double Star observations. They found that both the ion and electron entropy increase between the upstream and downstream regions. Using MMS observations of a terrestrial bow shock crossing, \citet{agapitov_energy_2023} showed that the ion entropy per particle increases significantly across the shock, primarily within the foot and ramp regions where reflected ions interact with the incoming solar-wind population. In contrast, the electron entropy per particle exhibited little variation across the shock.

\citet{lindberg_electron_2022} studied 22 MMS bow-shock crossings and found that the electron entropy per particle generally increases across the shock, with a strong dependence on the upstream electron plasma beta and electron heating. Extending the sample to 70 quasi-perpendicular bow shocks, \citeA{lindberg_statistical_2025-1} found that larger entropy increases are associated with lower upstream electron beta, higher Alfvén and electron thermal Mach numbers, and stronger electric-field fluctuations in the shock foot and ramp.
\rev{\citeA{gedalin_evolution_2026} illustrated these properties with a few test-particle calculations and one low-Mach-number PIC simulation, in which the entropy flux is conserved, without significant production, whereas the entropy per particle can vary.}

\citet{park_particle--cell_2012}, \citet{yang_full_2014}, and \citet{agapitov_energy_2023} have associated ion entropy per particle increase with reflected ion populations and ion-driven fluctuations within the shock foot and ramp. These reflected ions generate strongly nonthermal velocity distributions and enhanced fluctuations that may contribute to irreversible ion heating. Electrons, however, remain largely magnetized throughout the shock transition \citep{scudder_resolved_1986,scudder_review_1995}. \rev{Electron heating is often interpreted as more coherent and quasi-adiabatic, mainly driven by magnetic compression and by the cross-shock potential \(\Delta\varphi_{\rm HT}\). Here \(\Delta\varphi_{\rm HT}\) is the potential difference across the shock in the de Hoffmann--Teller (HT) frame, in which the upstream bulk velocity is parallel to the magnetic field. It is generally smaller than the potential \(\Delta\varphi_{\rm NIF}\) in the normal-incidence frame (NIF) \citep{goodrich_adiabatic_1984,scudder_review_1995}.} Turbulence and stochastic wave--particle interactions may nevertheless contribute to additional irreversible heating at stronger shocks \citep{bykov_electron_1999}. Consistent with this picture, entropy generation has been found to be reduced at subcritical shocks, where reflected ion populations and electron heating are weaker \citep{yang_full_2014}, while the fraction of the total shock heating transferred to electrons decreases systematically with increasing Mach number \citep{schwartz_electron_1988}.

Electron heating and the evolution of the core, halo, and strahl populations
across interplanetary (IP) shocks have previously been investigated statistically using fitted
Wind electron velocity distribution functions
\citep{wilson_electron_2019,wilson_electron_2019-1,wilson_electron_2020}. These studies showed substantial reshaping
of the electron distributions across shocks, from modest core heating at weaker
shocks to hotter, flatter core distributions at stronger shocks, while finding
only weak correlations with most macroscopic shock parameters.
The evolution of entropy across weak shocks, here defined as shocks with $M_{\rm ms}\lesssim4$, remains poorly characterized statistically. \rev{Its study requires precise measurements of the electron distribution function. In this work, we compare the electron entropy per particle upstream and downstream of weak IP shocks, and examine how its variation depends on the shock parameters. Bow-shock crossings are used for comparison. Our statistical analysis combines MMS observations of 9 IP shocks and 9 low-Mach-number bow-shock crossings (Table~\ref{tab:mms_shocks}), 33 IP shocks observed by Wind (Table~S1 of the Supporting Information), and the 22 terrestrial bow-shock events reported by \citeA{lindberg_electron_2022}, for which we use the published electron entropy variations. Most of the IP shocks were selected from the IP shock database \citep{kilpua_ipshocks_2026}. For the Wind events, the variation of the electron entropy per particle is estimated from plasma moments. The electron entropy flux is examined for the MMS events only. Ion entropy is not discussed, for the reasons given in Section~\ref{Data processing and limitations}. This study extends to weak shocks the statistical work of \citeA{lindberg_electron_2022} and \citeA{lindberg_statistical_2025-1}.}

\section{Data and Methods}\label{Data and method}

\subsection{Entropy Quantities and Conservation Laws}
\label{sec:theory}
\begin{revenv}
\noindent \textbf{Definitions.} The total entropy of a particle population,
\begin{equation}\label{eq:Stotal}
S_{\rm total}(t)=-k_B\int\!\!\int f(\mathbf r,\mathbf v,t)\ln f(\mathbf r,\mathbf v,t)\,d^3v\,d^3r ,
\end{equation}
is integrated over the whole system and depends only on time. Here, \(k_B\) is the Boltzmann constant, and \(f(\mathbf r,\mathbf v,t)\) is the distribution function (in \({\rm s^3\,m^{-6}}\)) at position \(\mathbf r\) and velocity \(\mathbf v\). \(S_{\rm total}\) is in \({\rm J\,K^{-1}}\). For a plasma, \(S_{\rm total}\) is summed over all species. Using the Boltzmann equation, one can show that entropy production originates solely from the collision term \citep{pitaevskii_course_2017}. In the collisionless limit (Vlasov equation), the total fine-grained entropy of an isolated system is therefore conserved.

Spacecraft measurements, however, provide access only to local quantities, which depend on position and time. For the electron distribution function \(f_e(\mathbf r,\mathbf v,t)\), we define the density \(n\), the entropy density \(s_e\), and the entropy per particle \(S_e\),
\begin{equation}
n(\mathbf r,t)=\int f_e\,d^3v,\qquad
s_e(\mathbf r,t)=-k_B\int f_e\ln f_e\,d^3v,\qquad
S_e(\mathbf r,t)=\frac{s_e(\mathbf r,t)}{n(\mathbf r,t)},
\label{eq:defs}
\end{equation}
in \({\rm m^{-3}}\), \({\rm J\,K^{-1}\,m^{-3}}\), and \({\rm J\,K^{-1}}\), respectively, and the corresponding particle flux and entropy flux,
\begin{equation}
\mathbf\Gamma_e(\mathbf r,t)=\int \mathbf v f_e\,d^3v=n\mathbf U_e,\qquad
\mathbf J_e(\mathbf r,t)=-k_B\int \mathbf v f_e\ln f_e\,d^3v ,
\label{eq:fluxes}
\end{equation}
in \({\rm m^{-2}\,s^{-1}}\) and \({\rm J\,K^{-1}\,m^{-2}\,s^{-1}}\), respectively, where \(\mathbf U_e(\mathbf r,t)\) is the electron bulk velocity (in \({\rm m\,s^{-1}}\)). The ratio \(J_e/\Gamma_e\) is in \({\rm J\,K^{-1}}\), like \(S_e\), and both are given in units of \(k_B\) in the figures. These definitions hold in any frame. Below, fluxes without superscript are in the shock rest frame, and those measured in the spacecraft (SC) frame are denoted by the superscript SC (Section~\ref{Processing of MMS Data}).

\textbf{Conservation laws.} For a collisionless plasma, the Vlasov equation gives a local conservation equation for the entropy \citep{parks_entropy_2012,gedalin_evolution_2026},
\begin{equation}
\frac{\partial s_e}{\partial t}+\nabla\cdot\mathbf J_e=0 .
\label{eq:vlasov}
\end{equation}
For a stationary, one-dimensional shock, all quantities vary only along the shock normal \(\hat{\mathbf n}\). In the shock rest frame, the normal components \(J_{e,n}=\mathbf J_e\cdot\hat{\mathbf n}\) and \(\Gamma_{e,n}=\mathbf\Gamma_e\cdot\hat{\mathbf n}=nU_{e,n}\) are then the same upstream and downstream, and so is their ratio, that is, the entropy carried per transmitted electron,
\begin{equation}
J_{e,n}^{\rm up}=J_{e,n}^{\rm down},\qquad
\Gamma_{e,n}^{\rm up}=\Gamma_{e,n}^{\rm down},\qquad
\frac{J_{e,n}}{\Gamma_{e,n}}={\rm const}.
\label{eq:conserv}
\end{equation}

\textbf{Entropy per particle and entropy flux.} Importantly, \(J_{e,n}/\Gamma_{e,n}\) is not, in general, equal to the local entropy per particle \(S_e\). Decomposing the electron velocity as \(\mathbf v=\mathbf U_e+(\mathbf v-\mathbf U_e)\) \citep{parks_entropy_2012}, we obtain
\begin{equation}
\frac{J_{e,n}}{\Gamma_{e,n}}=S_e+\frac{J^{\rm nc}_{e,n}}{\Gamma_{e,n}},
\qquad
J^{\rm nc}_{e,n}=-k_B\int (v_n-U_{e,n})\,f_e\ln f_e\,d^3v ,
\label{eq:ratio}
\end{equation}
where \(v_n=\mathbf v\cdot\hat{\mathbf n}\), \(U_{e,n}=\mathbf U_e\cdot\hat{\mathbf n}\), and \(J^{\rm nc}_{e,n}\) is the non-convective entropy flux, which is carried mostly by the electron heat flux. It vanishes for a distribution that is isotropic in the electron bulk frame, and the entropy per particle is then conserved, as in an ideal fluid or MHD flow without dissipation. More generally, for an arbitrary distribution function, if both fluxes are conserved,
\begin{equation}
\Delta S_e\equiv S_{e,\rm down}-S_{e,\rm up}=-\frac{J^{\rm nc,down}_{e,n}-J^{\rm nc,up}_{e,n}}{\Gamma_{e,n}} .
\label{eq:dSnc}
\end{equation}
The local entropy per particle may therefore increase, decrease, or remain unchanged across the shock while the entropy flux remains conserved.

\textbf{Summary.} The following quantities must be distinguished. (i) The total entropy of the plasma, \(S_{\rm total}(t)\) (Equation~\ref{eq:Stotal}, summed over all species), is conserved for an isolated collisionless system. (ii) The local electron entropy per particle, \(S_e(\mathbf r,t)\), is not a conserved quantity. It can increase or decrease across the shock because of the non-convective term (Equation~\ref{eq:dSnc}). A decrease in \(S_e\) therefore does not imply negative entropy production. (iii) The entropy condition that selects the physical branch of a fluid shock applies to the whole plasma, and does not constrain the sign of \(\Delta S_e\) alone. (iv) The electron entropy flux along the normal, \(J_{e,n}\), is conserved across a stationary, one-dimensional, collisionless shock (Equation~\ref{eq:conserv}). It can increase or decrease if one of these assumptions is not satisfied. A variation of \(J_{e,n}\) alone therefore does not demonstrate entropy production.
\end{revenv}

\subsection{Data}

\noindent The MMS mission is a four-spacecraft tetrahedral constellation designed to investigate kinetic-scale processes in space plasmas, particularly magnetic reconnection, turbulence, and collisionless shock dynamics \citep{burch_magnetospheric_2016}. Each spacecraft is equipped with a comprehensive suite of field and plasma instruments.

The FIELDS investigation \citep{torbert_fields_2016} comprises two axial and four spin-plane double-probe electric field sensors (ADP and SDP) \citep{ergun_axial_2016,lindqvist_spin-plane_2016}, a pair of fluxgate magnetometers (FGM) \citep{russell_magnetospheric_2016}, and a search-coil magnetometer (SCM) \citep{lecontel_search-coil_2016}. In this study, we use burst-mode measurements whenever available (typically FGM at $\sim$128~Hz and electric field measurements at $\sim$8192~Hz); otherwise, we use survey FGM measurements at $\sim$16~Hz together with fast-mode electric field measurements at $\sim$32~Hz.

The Fast Plasma Investigation (FPI) consists of four dual-head electron and ion electrostatic analyzers on each spacecraft \citep{pollock_fast_2016}. We use high-cadence electron and proton distribution functions whenever available, providing full solid-angle measurements at approximately 33.3~Hz for electrons and 6.7~Hz for protons. Otherwise, we use fast-mode measurements \rev{with one distribution every 4.5~s} for both species. FPI measures three-dimensional distribution functions over an energy range from approximately 10~eV to 30~keV/q. Through electrostatic field-of-view deflection, the eight electron (or ion) spectrometers together provide nearly $4\pi$~sr coverage with an angular resolution of $11.25^{\circ}$. \rev{We use data from MMS1, except for the shocks of 2018/01/08 and 2017/11/02, for which we use MMS4 and MMS3, respectively.}

We also use data from the Wind spacecraft \citep{harten_design_1995,ogilvie_wind_1997,wilson_quarter_2021}. Specifically, we use proton and electron moments (\texttt{wi\_h1\_swe}, \texttt{wi\_h5\_swe}) from the SWE instrument \citep{ogilvie_swe_1995} together with magnetic field measurements (\texttt{wi\_h2\_mfi}) from the MFI instrument \citep{lepping_wind_1995}.

\subsection{Data Processing and Limitations}
\label{Data processing and limitations}

\subsubsection{Processing of MMS Data}
\label{Processing of MMS Data}
\noindent \rev{The integrals of Section~\ref{sec:theory} are computed as sums over the velocity-space bins of FPI.} The electron entropy per particle is computed as
\citep{parks_entropy_2012,lindberg_electron_2022,agapitov_energy_2023,lindberg_statistical_2025-1}:
\begin{equation}\label{eq:Se}
S_e(t)
=
-\frac{k_B}{n}
\sum_{i,j,k}
f_{ijk}
\ln\left(\frac{f_{ijk}}{f_{\rm ref}}\right)
\Delta^3 v_{ijk},
\end{equation}
where $f_{ijk}$ is the corrected electron phase-space density in each
velocity-space bin \rev{(see the correction below)}, $k_B$ is the Boltzmann constant, and
$\Delta^3v_{ijk}$ is the corresponding velocity-space volume.
\rev{The electron density, $n=\sum_{i,j,k}f_{ijk}\Delta^3v_{ijk}$, is obtained
from the same corrected distribution function and includes the reconstructed
low-energy contribution.}
The measured energy bins are converted to velocity space \rev{in the SC frame} using
$v^{\rm SC}=\sqrt{2E_{\rm corr}/m_e}$, where $E_{\rm corr}$ is corrected for the
spacecraft potential, and the velocity-space volume is calculated as
$\Delta^3v_{ijk}=(v_i^{\rm SC})^2\Delta v_i^{\rm SC}\Delta\Omega_{jk}$, where
$\Delta\Omega_{jk}$ is the solid angle subtended by the corresponding
angular bin. Before evaluating the logarithm, $f$ is expressed in SI units
of ${\rm s^3\,m^{-6}}$, corresponding to
$f_{\rm ref}=1~{\rm s^3\,m^{-6}}$. The choice of $f_{\rm ref}$ only sets
an additive constant in the absolute entropy and therefore does not affect
the upstream-to-downstream entropy variation $\Delta S_e$.
For all events, we present \(\Delta S_{\rm e}/k_{\rm B}\), \rev{the difference between the mean downstream and upstream electron entropy per particle (Equation~\ref{eq:dSnc})}, as a function of different plasma and shock parameters.

The electron particle flux and entropy flux are obtained from the first velocity moments of the distribution\rev{, measured in the SC frame},
\begin{equation}\label{eq:Gamma}
\mathbf{\Gamma}_e^{\rm SC}
=
\sum_{i,j,k}
\mathbf v_{ijk}^{\rm SC} f_{ijk}\,\Delta^3v_{ijk},
\end{equation}
and
\begin{equation}\label{eq:J}
\mathbf J_{e}^{\rm SC}
=
-k_B
\sum_{i,j,k}
\mathbf v_{ijk}^{\rm SC} f_{ijk}\ln(f_{ijk})\,\Delta^3v_{ijk}.
\end{equation}
\rev{The quantities \(f_{ijk}\), \(\Delta^3v_{ijk}\), \(n\), \(s_e\), and \(S_e\) do not depend on the frame and have no superscript.} The components along the shock normal are then
\begin{equation}\label{eq:normal}
\Gamma_{e,n}^{\rm SC}
=
\mathbf{\Gamma}_e^{\rm SC}\cdot\hat{\mathbf n},
\qquad
J_{e,n}^{\rm SC}
=
\mathbf J_{e}^{\rm SC}\cdot\hat{\mathbf n}.
\end{equation}
To evaluate the conservation laws \rev{(Equation~\ref{eq:conserv})}, these quantities are transformed from the SC frame to the shock rest frame according to
\begin{equation}\label{eq:Gsh}
\Gamma_{e,n}
=
\Gamma_{e,n}^{\rm SC}
-
V_{\rm sh} n,
\end{equation}
and
\begin{equation}\label{eq:Jsh}
J_{e,n}
=
J_{e,n}^{\rm SC}
-
V_{\rm sh} s_e,
\end{equation}
where \(V_{\rm sh}\) is the signed shock velocity along \(\hat{\mathbf n}\)\rev{, and \(s_e=nS_e\)}. The shock velocity is determined by imposing conservation of the mean particle flux between the upstream and downstream intervals,
\begin{equation}\label{eq:Vsh}
V_{\rm sh}
=
\frac{
\left\langle \Gamma_{e,n}^{\rm SC}\right\rangle_{\rm down}
-
\left\langle \Gamma_{e,n}^{\rm SC}\right\rangle_{\rm up}
}{
\left\langle n\right\rangle_{\rm down}
-
\left\langle n\right\rangle_{\rm up}
}.
\end{equation}

\begin{revenv}
\textbf{Variation of the entropy flux.} Because \(V_{\rm sh}\) is obtained from the conservation of \(\Gamma_{e,n}\), this conservation is an assumption and not a result, and \(\Delta J_{e,n}\simeq\Gamma_{e,n}\,\Delta(J_{e,n}/\Gamma_{e,n})\). Both variations carry the same information. We use \(\Delta(J_{e,n}/\Gamma_{e,n})\), which is less noisy and can be compared directly with \(\Delta S_e\). An error \(\delta V_{\rm sh}\) on the shock velocity changes the ratio on each side by
\begin{equation}
\delta\!\left(\frac{J_{e,n}}{\Gamma_{e,n}}\right)=\frac{\delta V_{\rm sh}}{U_{e,n}}\left(\frac{J_{e,n}}{\Gamma_{e,n}}-S_e\right),
\label{eq:dratio}
\end{equation}
which is large when the non-convective part is large or when the flow is slow in the shock frame. In contrast, \(\Delta S_e\) depends on neither \(V_{\rm sh}\) nor the normal. We therefore focus mainly on \(\Delta S_e\), which is less uncertain. It is also the quantity most often studied \citep{parks_entropy_2012,lindberg_electron_2022,agapitov_energy_2023,lindberg_statistical_2025-1}, although the entropy flux, as the conserved quantity, is physically more meaningful. The uncertainties on \(\Delta S_e\) are discussed at the end of this section for MMS, in Section~\ref{sec:wind} for Wind, and in \ref{app:proc}. Those on the shock parameters and on the entropy flux are discussed in Section~\ref{sec:selection} and in \ref{app:proc}.
\end{revenv}

\rev{\textbf{Correction of the electron distributions.}} Electron distribution functions are processed following \citet{lindberg_electron_2022,lindberg_statistical_2025-1}, including corrections for spacecraft potential and secondary electrons \citep{gershman_spacecraft_2017}. For the entropy per particle, the unmeasured low-energy part of the distribution is treated following \citet{lindberg_statistical_2025-1}, while for the entropy and particle fluxes it is reconstructed with a shifted Maxwellian centered on the measured electron bulk velocity. The corresponding contributions to \(n\), \(\mathbf{\Gamma}_e^{\rm SC}\), \(s_e\), and \(\mathbf J_{e}^{\rm SC}\) are then obtained by numerical integration over the unmeasured region of velocity space.

In this work, we focus primarily on electrons. Solar-wind ion distribution
functions measured by MMS are often narrow and strongly beam-like, making
kinetic quantities such as the ion entropy particularly sensitive to
instrumental resolution \citep{lindberg_electron_2022}. We therefore do not interpret the ion entropy
quantitatively.

\rev{\textbf{Uncertainty on \(\Delta S_e\).}} \rev{We estimated the uncertainty in two ways and kept the larger value for each event. The first estimate} combines the fluctuations within the upstream and downstream intervals, estimated using a robust median absolute deviation, with the uncertainty associated with the low-energy correction. The latter is estimated by varying the contribution of the reconstructed low-energy population by \(\pm40\%\), and the two contributions are combined in quadrature. \rev{The second estimate is the largest change of \(\Delta S_e\) found when we vary the intervals, the low-energy channels, and the spacecraft potential (\ref{app:proc}); it is the larger one for seven of the 18 events. The value kept is given in Table~\ref{tab:mms_shocks}. It is used in all figures and in the calculation of the entropy flux. The sign of \(\Delta S_e\) is robust for eight of the nine IP shocks, but it is not established for 2022/01/18, which has the smallest decrease. For the nine bow-shock crossings, the uncertainty range excludes zero for the two decreases (2020/11/12 at 10:48 and 2020/11/21) and for the two crossings of 24 April 2023, but it reaches zero for the five others.}

\subsubsection{Processing of Wind Data}
\label{sec:wind}

\noindent To increase the number of events included in the statistical analysis, we also consider interplanetary shocks observed by Wind. \rev{For Wind, we use plasma moments. The electron entropy per particle is estimated from the measured density and temperature, assuming an ideal gas with a constant heat capacity.} Under these assumptions, Equation~(13) of \citep{lindberg_electron_2022} gives \(\Delta S_e\) as a function of the density and temperature variations using an effective electron adiabatic index, \(\gamma_{\rm eff}\)
\begin{equation}\label{eq:dSmom}
\frac{\Delta S_{\rm e}}{k_{\rm B}}
=
\frac{1}{\gamma_{\rm eff}-1}
\ln\!\left(\frac{T_{\rm e,down}}{T_{\rm e,up}}\right)
-
\ln\!\left(\frac{n_{\rm down}}{n_{\rm up}}\right).
\end{equation}
Written this way, \(\Delta S_{\rm e}<0\) is equivalent to \(T_{\rm e,down}/T_{\rm e,up}<(n_{\rm down}/n_{\rm up})^{\gamma_{\rm eff}-1}\), that is, to sub-adiabatic electron heating in the isotropic sense. For the Wind events the entropy result and the heating result are therefore two statements of the same measurement, and only the MMS events provide an entropy determination that is independent of the temperature and density ratios. We return to this point in Section~\ref{Result: Toward a statistical analysis}. The entropy flux, however, cannot be determined from plasma moments alone.

This effective index can be constrained using events for which the full electron distribution function is available. Although individual values show some variability, their mean remains close to \(\gamma_{\rm eff}=5/3\) \citep{lindberg_electron_2022}. The choice of \(\gamma_{\rm eff}\) is further discussed in Section~\ref{Result: Toward a statistical analysis}. \rev{As for MMS, the uncertainty given for the Wind events is estimated by varying the upstream and downstream intervals (\ref{app:proc}). It does not include the effect of \(\gamma_{\rm eff}\).}

\subsubsection{Shock Processing}
\label{sec:selection}

\noindent \rev{The MMS events are listed in Table~\ref{tab:mms_shocks}. The 9 bow-shock crossings include two crossings of 24 April 2023 with a low Mach number and a very low \(\beta_e\), reported by \citeA{graham_structure_2025}. Three other IP shocks observed by MMS were excluded, as explained below. Seven other IP shocks observed by Wind are already included as MMS events and are used only to compare the two methods (Table~S2).} The upstream and downstream intervals are selected manually for each event. As discussed in the Introduction, the electron population immediately downstream of a collisionless shock is not necessarily fully relaxed or in local thermodynamic equilibrium. We therefore select upstream and downstream intervals sufficiently close to the shock to characterize the plasma states directly associated with the same crossing, while excluding the ramp and the strongest transient fluctuations. The same intervals are used to evaluate all plasma and entropy quantities, ensuring consistency among the derived shock parameters. These intervals thus characterize the immediate downstream state rather than a fully relaxed asymptotic downstream region. Selecting a more distant downstream interval could instead sample subsequent plasma evolution or unrelated structures that are not directly associated with the shock transition.

The procedures used to determine the shock parameters, including the shock normal and Mach number, are similar to those described by \citet{lindberg_electron_2022}. The shock normal is estimated from coplanarity, and its uncertainty constitutes a significant source of uncertainty in the derived shock parameters. We account for this by varying the normal direction within its estimated uncertainty and propagating the resulting spread in the calculated quantities.

\begin{revenv}
The Mach numbers are obtained from the upstream flow speed along the shock normal in the shock frame, \(U_1\), which we estimate in two ways. The first uses conservation of the mass flux,
\begin{equation}
U_1^{\rm mass}=\frac{\left|V_{n,\rm up}^{\rm SC}-V_{n,\rm down}^{\rm SC}\right|}{1-n_{\rm up}/n_{\rm down}},
\label{eq:U1_mass}
\end{equation}
where \(V_n^{\rm SC}\) is the plasma velocity along the normal in the SC frame. The second uses conservation of the normal momentum flux,
\begin{equation}
\left(U_1^{\rm mom}\right)^2=\frac{\left[\,n k_{\rm B}(T_e+T_i)+B^2/2\mu_0\,\right]_{\rm up}^{\rm down}}{m_p n_{\rm up}\left(1-n_{\rm up}/n_{\rm down}\right)},
\label{eq:U1_mom}
\end{equation}
where the brackets denote the downstream minus upstream difference and \(T_e\) is the core electron temperature. Both use the measured density ratio, but \(U_1^{\rm mass}\) depends on the velocity jump and on the shock normal, whereas \(U_1^{\rm mom}\) depends on the pressure jump. In both cases, \(M_{\rm A}=U_1/V_{\rm A}\) and \(M_{\rm ms}=U_1/V_{\rm f}\), where \(V_{\rm f}\) is the fast magnetosonic speed for propagation at the angle \(\theta_{Bn}\), calculated from the upstream parameters with a sound speed \(c_s^2=(5/3)k_{\rm B}(T_e+T_i)/m_p\).

For the MMS events, the upstream ion temperature is taken from the 1-min OMNI data (proton temperature, time-shifted to the bow-shock nose) \citep{king_solar_2005}, because FPI/DIS does not resolve the cold solar-wind ion beam and gives values several times larger. We subtract the excess found upstream, \(T_{i,\rm up}^{\rm DIS}-T_{i,\rm up}^{\rm OMNI}\), from the downstream FPI/DIS temperature, assuming that it is the same on both sides of the shock. The two crossings of 24 April 2023 are treated differently: we use the upstream value of 3~eV given by \citeA{graham_structure_2025}, and the downstream temperature is not corrected, because the correction would make it negative for one of them. For the Wind events, both ion temperatures are measured by Wind.

For the MMS events, the uncertainties on \(M_{\rm ms}\) also include the effect of the difference between the FPI/DIS and OMNI ion temperatures. We recalculated \(M_{\rm ms}^{\rm mass}\) with the FPI/DIS temperature upstream, and \(M_{\rm ms}^{\rm mom}\) in two ways: with the uncorrected FPI/DIS temperatures on both sides, and with the downstream correction removed (or applied, for 24 April 2023). The larger change is added in quadrature. This estimate is conservative, because FPI/DIS is known to overestimate the ion temperature in the solar wind.

Both Mach numbers are listed in Tables~\ref{tab:mms_shocks} and~S1. They agree well on average, with a median ratio \(M_{\rm ms}^{\rm mom}/M_{\rm ms}^{\rm mass}\) of 1.04 for the MMS events and 0.97 for the Wind events, but individual Wind events differ by up to a factor of about two. We use \(M_{\rm ms}^{\rm mom}\) in the figures, because it is available and larger than unity for all events. In contrast, for four of the nine bow-shock crossings, mass conservation gives a shock motion opposite to that required by the observed order of the upstream and downstream regions. This happens easily at the bow shock, which is almost stationary: its speed is a small difference between two large fluxes, and a small error on the measured density can reverse its sign. Mass conservation also gives an \(M_{\rm ms}^{\rm mass}\) slightly below unity for two Wind events.

For the two crossings of 24 April 2023, FPI underestimates the upstream density (4.6 and 4.8~cm\(^{-3}\), compared with 6.5~cm\(^{-3}\) from the Langmuir waves; \citeNP{graham_structure_2025}). Our Mach numbers agree with theirs, and using their density would only make \(\Delta S_e\) larger, by about \(0.3\,k_B\).
\end{revenv}

\begin{revenv}
We also estimated \(V_{\rm sh}\) from the arrival times of the shock at the four spacecraft. Because the spacecraft were only 10--40~km apart, this timing is reliable for only 7 of the 18 MMS shocks. For the two IP shocks among them, it agrees within about 15\% with mass conservation, calculated here with the ion velocity: 429 and 489~km~s\(^{-1}\) for 2022/02/01, and 372 and 371~km~s\(^{-1}\) for 2022/03/10. The timing also gives its own normal, which differs from the coplanarity normal by about \(20^\circ\). With the coplanarity normal, it gives 476 and 427~km~s\(^{-1}\). For the three bow-shock crossings of 2017 and 2018, the two speeds differ by 15--60~km~s\(^{-1}\), which is comparable to the speed of the shock itself. For the two crossings of 24 April 2023, the timing gives 72 and 38~km~s\(^{-1}\), close to the published values (60 and 40~km~s\(^{-1}\); \citeNP{graham_structure_2025}).
\end{revenv}

\begin{revenv}
Because MMS remains close to Earth, foreshock electrons or ions may affect the measurements \citep{eastwood_foreshock_2005}. We checked this for each IP shock. First, we tested whether the magnetic field line through MMS, assumed to be straight, reaches a model bow shock. The shape of this model is that of \citeA{farris_thickness_1991}, with its axis along the solar-wind flow. Its standoff distance is calculated from the upstream Mach number \citep{farris_determining_1994} and from the magnetopause distance of \citeA{shue_magnetopause_1998}. Table~\ref{tab:mms_shocks} gives the percentage of the upstream interval during which the line reaches the model, that is, during which MMS is magnetically connected to the bow shock. More details are given in Table~S3. For 2022/01/18, MMS is connected only between the upstream interval and the shock. For 2023/12/28, MMS is located at the edge of the model bow shock. A connection means that particles from the bow shock can reach MMS, and not that they are observed. Second, we searched for 100--600~eV electrons coming from the bow shock and compared their direction with that measured by Wind/3DP for the same shock \citep{lin_wind_elpd_2021}. Two events are contaminated, 2024/01/03 and 2024/02/01, and are not included in the statistics. A third event, 2026/01/19, is excluded because of a strong background of penetrating energetic particles. The shock of 2024/01/03 is included in the Wind sample, because it was also observed by Wind, far from Earth\textquoteright s bow shock.

We kept the five IP shocks for which MMS is connected at some time because we found no evidence that their measurements are contaminated. For 2022/01/18 and 2022/02/01, no electrons from the bow shock are found in the intervals used. For 2024/01/25, sunward electrons are observed, but also by Wind, and they are thus mostly of solar-wind origin. For 2017/10/21 and 2023/12/28, electrons from the bow shock would propagate in the same sense as the strahl and cannot be distinguished from it. For these last three events, attributing the excess field-aligned flux upstream to the bow shock changes \(\Delta S_e\) by less than \(0.1\,k_B\), without changing its sign. Moreover, the four events that are never connected all have \(\Delta S_e<0\) (mean \(-0.34\,k_B\)). Without the three events connected during more than 90\% of the upstream interval, \(\Delta S_e\) is still negative for all events (mean \(-0.34\,k_B\) instead of \(-0.38\,k_B\)), and the weighted mean variation of \(J_{e,n}/\Gamma_{e,n}\) is \(-0.05\pm0.12\,k_B\) instead of \(-0.08\pm0.11\,k_B\). The decrease is therefore not due to the foreshock.
\end{revenv}

\begin{table}
\centering\renewcommand{\arraystretch}{0.6}
\setlength{\tabcolsep}{2pt}
\caption{\rev{List of MMS shocks. The fast magnetosonic and Alfv\'en Mach numbers, $M_{\rm ms}$ and $M_A$, are given for two estimates of the upstream speed: conservation of the mass flux (``mass'') and of the normal momentum flux (``mom.''). $\beta_{\rm up}$ is the total upstream plasma beta, and $\gamma_{\rm eff}$ is the effective electron adiabatic index that reproduces the measured $\Delta S_e$ (Equation~\ref{eq:dSmom}). The uncertainty on $\Delta S_e$ is defined in Section~\ref{Processing of MMS Data}; the uncertainty on $\theta_{Bn}$ is $1\sigma$, and those on $M_{\rm ms}$ also include the effect of the ion temperature (Section~\ref{sec:selection}). ``Connected'' is the percentage of the upstream interval during which the magnetic field line through MMS reaches a model of Earth's bow shock. It describes only the geometry and not a contamination, which was tested separately (Section~\ref{sec:selection}). Dots in the ``mass'' columns: mass conservation gives the wrong sense for the slow motion of the bow shock (Section~\ref{sec:selection}). Dots in the $\gamma_{\rm eff}$ column: the electron temperature increases by less than 10\%, so that $\gamma_{\rm eff}-1$ is a ratio of two quantities close to zero and is not constrained.}}
\label{tab:mms_shocks}
\footnotesize
\begin{tabular}{ccccccccccc}
\hline
 & & & \multicolumn{2}{c}{$M_{\rm ms}$} & \multicolumn{2}{c}{$M_A$} & & & & \\
Date \& time (UT) & Nature & $\theta_{Bn}$ ($^\circ$) & mass & mom. & mass & mom. & $\beta_{\rm up}$ & $\gamma_{\rm eff}$ & $\Delta S_e/k_B$ & Connected (\%) \\
\hline
2017-10-21 06:10:23 & IP & $78.3 \pm 8.4$ & $1.57 \pm 0.63$ & $1.37 \pm 0.37$ & $2.76$ & $2.41$ & 2.54 & 1.51 & $-0.26 \pm 0.13$ & 100 \\
2018-01-08 06:41:11 & IP & $61.6 \pm 7.7$ & $1.93 \pm 0.43$ & $2.23 \pm 0.22$ & $2.67$ & $3.08$ & 1.23 & 1.66 & $-0.36 \pm 0.11$ & 0 \\
2021-12-19 13:08:20 & IP & $81.1 \pm 4.6$ & $1.29 \pm 0.48$ & $1.38 \pm 0.32$ & $1.72$ & $1.84$ & 0.95 & 1.68 & $-0.29 \pm 0.18$ & 0 \\
2022-01-18 23:36:36 & IP & $78.5 \pm 4.0$ & $1.42 \pm 0.42$ & $1.46 \pm 0.33$ & $1.70$ & $1.75$ & 0.54 & 1.73 & $-0.17 \pm 0.32$ & 0$^a$ \\
2022-02-01 22:18:36 & IP & $34.6 \pm 4.0$ & $1.94 \pm 0.29$ & $2.19 \pm 0.19$ & $2.18$ & $2.47$ & 0.69 & 1.60 & $-0.53 \pm 0.09$ & 36 \\
2022-03-10 17:13:00 & IP & $78.9 \pm 6.1$ & $1.19 \pm 0.45$ & $1.24 \pm 0.30$ & $1.46$ & $1.52$ & 0.62 & 1.73 & $-0.30 \pm 0.18$ & 0 \\
2023-12-17 07:37:07 & IP & $74.6 \pm 8.3$ & $1.96 \pm 0.57$ & $2.21 \pm 0.38$ & $3.56$ & $4.00$ & 2.80 & 1.64 & $-0.39 \pm 0.14$ & 0 \\
2023-12-28 23:45:32 & IP & $49.2 \pm 5.7$ & $1.72 \pm 0.41$ & $1.88 \pm 0.24$ & $2.66$ & $2.91$ & 2.03 & \dots & $-0.75 \pm 0.28$ & 93 \\
2024-01-25 06:20:46 & IP & $53.3 \pm 4.0$ & $1.34 \pm 0.75$ & $1.24 \pm 0.54$ & $2.32$ & $2.14$ & 2.73 & \dots & $-0.35 \pm 0.11$ & 100 \\
\hline
2015-11-03 08:52:03 & Bow & $72.9 \pm 4.0$ & \dots & $3.03 \pm 0.31$ & \dots & $5.18$ & 2.37 & 1.57 & $+0.18 \pm 0.51$ & -- \\
2017-11-02 08:29:20 & Bow & $65.7 \pm 8.4$ & $3.46 \pm 0.56$ & $3.51 \pm 0.44$ & $5.40$ & $5.48$ & 1.86 & 1.62 & $+0.49 \pm 0.49$ & -- \\
2018-04-20 08:05:15 & Bow & $66.7 \pm 4.4$ & \dots & $2.34 \pm 0.20$ & \dots & $2.76$ & 0.54 & 1.60 & $+0.01 \pm 0.35$ & -- \\
2018-04-20 08:13:25 & Bow & $84.7 \pm 6.0$ & $2.34 \pm 0.31$ & $2.42 \pm 0.23$ & $2.84$ & $2.94$ & 0.57 & 1.62 & $+0.20 \pm 0.40$ & -- \\
2020-11-12 10:48:59 & Bow & $77.9 \pm 8.5$ & $2.67 \pm 0.40$ & $2.76 \pm 0.29$ & $5.74$ & $5.94$ & 4.40 & 1.53 & $-0.32 \pm 0.15$ & -- \\
2020-11-12 11:44:38 & Bow & $53.9 \pm 3.9$ & $3.19 \pm 0.64$ & $3.18 \pm 0.49$ & $6.06$ & $6.04$ & 3.46 & 1.59 & $+0.08 \pm 0.13$ & -- \\
2020-11-21 17:34:08 & Bow & $61.5 \pm 3.9$ & $2.69 \pm 0.26$ & $2.70 \pm 0.19$ & $3.13$ & $3.14$ & 0.51 & 1.70 & $-0.22 \pm 0.13$ & -- \\
2023-04-24 04:02:03 & Bow & $76.0 \pm 3.9$ & \dots & $1.87 \pm 0.14$ & \dots & $1.89$ & 0.03 & 1.64 & $+2.08 \pm 0.24$ & -- \\
2023-04-24 04:20:59 & Bow & $68.1 \pm 8.4$ & \dots & $1.73 \pm 0.14$ & \dots & $1.75$ & 0.03 & 1.61 & $+1.70 \pm 0.31$ & -- \\
\hline
\multicolumn{11}{l}{Analyzed but not used in the results (see note)}\\
2024-01-03 05:34:34$^b$ & IP & $29.1 \pm 8.3$ & $1.71 \pm 0.37$ & $1.94 \pm 0.29$ & $1.93$ & $2.18$ & 0.81 & 1.55 & $-0.41 \pm 0.18$ & 4 \\
2024-02-01 06:06:18$^b$ & IP & $57.0 \pm 8.4$ & $1.43 \pm 0.46$ & $1.58 \pm 0.24$ & $1.82$ & $2.00$ & 0.90 & 1.65 & $-0.28 \pm 0.06$ & 43 \\
2026-01-19 19:16:26$^c$ & IP & $22.9 \pm 8.3$ & $3.92 \pm 0.75$ & $3.67 \pm 0.44$ & $4.97$ & $4.65$ & 1.54 & 1.33 & $+0.80 \pm 0.36$ & 100 \\
\hline
\end{tabular}
\par\smallskip\footnotesize $^a$ MMS is connected only between the upstream interval and the shock. $^b$ Electrons coming from Earth's bow shock affect the downstream interval (2024-01-03) or both intervals (2024-02-01). $^c$ Strong background produced by penetrating energetic particles. The listed values are not corrected for these effects.
\end{table}

\begin{revenv}
The uncertainty on \(\Delta(J_{e,n}/\Gamma_{e,n})\) is obtained by repeating its calculation many times with random changes of the uncertain quantities, mainly the shock normal and the flow speed in the shock frame (\ref{app:proc}). We present two cases in Section~\ref{Examples of the Processing of two IP Shocks} and the results for all events in Section~\ref{Result: Toward a statistical analysis}.
\end{revenv}

\subsection{Examples of the Processing of two IP Shocks}
\label{Examples of the Processing of two IP Shocks}
\noindent We begin by presenting a detailed analysis of two IP shocks observed on 2018/01/08 \rev{and 2022/02/01}.

\subsubsection{Case 1: 2018/01/08}
\label{Case 1: 2018/01/08}

\noindent On 8 January 2018 at 06:41:10.7~UT, the four MMS spacecraft encountered a fast-forward IP shock.
This event has previously been analyzed by \citep{cohen_high-resolution_2019,hanson_cross-shock_2019,hanson_shock_2020,balikhin_whistler_2026,colomban_nonlinear_2026}.

\begin{figure}
\centering\includegraphics[width=0.92\linewidth]{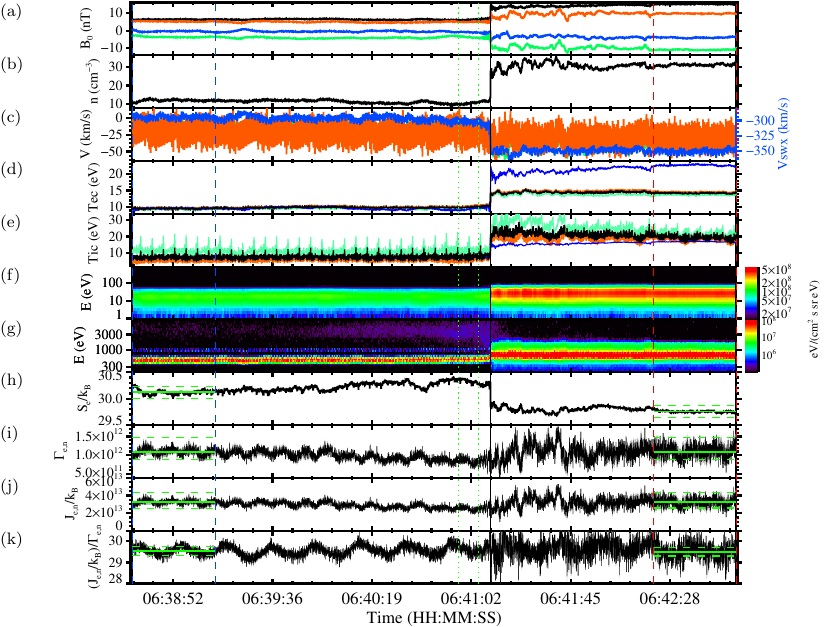}
\caption{The IP shock observed by MMS on 8 January 2018 at 06:41:10.7 UT.
\rev{(a): Background magnetic field, \(\mathbf{B}_0\). The magnitude \(|\mathbf{B}_0|\) is shown in black, while the \(X\)-, \(Y\)-, and \(Z\)-components (GSE coordinates) are shown in blue, green, and orange, respectively.
The dashed blue and red lines bound the upstream and downstream intervals, respectively, together with the edges of the panels; the dotted green lines bound an interval just before the ramp, which is not used in the averages, and the black line marks the shock.
(b): Plasma density.
(c): Solar-wind velocity, \(\mathbf{V}_{\rm SW}\), with the same color coding as in panel (a).
(d): Electron core temperature: \(T_{\rm ec}\) (black), \(T_{{\rm ec}\parallel}\) (green), \(T_{{\rm ec}\perp}\) (orange), and \(|\mathbf{B}_0|\) (blue, scaled to the mean upstream value of \(T_{\rm ec}\)).
(e): Same as panel (d) for protons.
(f): Omnidirectional electron energy flux, in eV\,cm\(^{-2}\)\,s\(^{-1}\)\,sr\(^{-1}\)\,eV\(^{-1}\). Photoelectrons are removed and the energies are shifted by a constant value to account for the spacecraft potential.
(g): Omnidirectional ion energy flux in the spacecraft frame, in the same units.
(h): Electron entropy per particle, \(S_e/k_B\).
(i): Electron particle flux along the shock normal in the shock rest frame, \(\Gamma_{e,n}\) (m\(^{-2}\)\,s\(^{-1}\)).
(j): Electron entropy flux along the shock normal in the shock rest frame, \(J_{e,n}/k_B\) (m\(^{-2}\)\,s\(^{-1}\)).
(k): Ratio of the electron entropy flux to the particle flux, \(J_{e,n}/(k_B\Gamma_{e,n})\).
In panels (i)--(k), the black lines are corrected for the spin tone of the electron bulk velocity, using the estimate provided in the FPI moments files; the gray lines show the uncorrected values.
Solid green lines: mean values in the selected intervals. Dashed green lines: uncertainties, which are that on \(\Delta S_e/k_B\) in (h) (Table~\ref{tab:mms_shocks}), the 16--84\% ranges of the calculations of \ref{app:proc} in (i) and (j), where the upstream and downstream errors are not independent, and the uncertainty on the variation of \(J_{e,n}/\Gamma_{e,n}\) in (k) (Figure~\ref{fig:flux}).}}
\label{Fig1}
\end{figure}

MMS measurements captured a sharp magnetic field ramp lasting less than 0.1~s, indicating a well-defined shock transition (Figure~\ref{Fig1}a). Across the shock, the magnetic field magnitude increased by a factor of approximately \rev{2.4}, together with a density increase by a factor of about \rev{2.6} (Figures~\ref{Fig1}a and \ref{Fig1}b). The sharp transition is characteristic of quasi-perpendicular IP shocks, while the relatively strong compression is consistent with a moderate-to-strong shock.

The electron core temperature increased moderately from about 9.6 to 14.1~eV, with no significant anisotropy between the parallel and perpendicular components (Figure~\ref{Fig1}d). 
In contrast, the proton core temperature measured by FPI/DIS increases strongly from about 7.1 to 20.5~eV \rev{(the upstream value is overestimated; OMNI gives 1.2~eV)}, with a marked parallel anisotropy (Figure~\ref{Fig1}e). 
The solar wind bulk velocity decreases across the shock, consistent with plasma deceleration and compression (Figure~\ref{Fig1}c).

Energetic protons in the 2--7~keV range, with dynamics consistent with classical shock drift acceleration (SDA), are observed upstream (Figure~\ref{Fig1}g) \citep{hanson_shock_2020}.
The upstream core electron beta is $\beta_{e,\mathrm{up}} \approx 1.09$ and the upstream proton beta is \rev{$\beta_{i,\mathrm{up}} \approx 0.14$}, where
\begin{equation}\label{eq:beta}
\beta_{j,\mathrm{up}} = \frac{2 \mu_0 n_{\rm up} k_B T_{j,\mathrm{up}}}{B_{\rm up}^2}, \qquad j=i,e.
\end{equation}
These values indicate that the thermal and magnetic pressures are comparable\rev{, the former being mainly due to electrons}. Here, $n_{\rm up}$, $T_{j,\mathrm{up}}$, and $B_{\rm up}$ denote the upstream density, temperature, and magnetic field magnitude, respectively.

The shock normal direction, \(\mathbf{n}\), is determined using a mixed-mode coplanarity method \citep{schwartz_shock_1998}. The resulting angle between the shock normal and the upstream magnetic field, \(\mathbf{B}_{\rm up}\), is \(\theta_{Bn} = \rev{61.6 \pm 7.7}^{\circ}\), classifying the shock as quasi-perpendicular.

The shock speed relative to the spacecraft, estimated from particle-flux conservation, is
\begin{equation}\label{eq:Vshval}
|V_{\rm sh}| = \rev{339 \pm 30}~\mathrm{km/s}.
\end{equation}
This corresponds to an Alfvén Mach number of \rev{\(M_{\rm A}=2.67\) and a fast magnetosonic Mach number of \(M_{\rm ms}=1.93\pm0.43\) (\(2.23\pm0.22\) with the momentum balance)}, placing the shock above the first critical Mach number (\(M_{\rm cr1}=1.5\pm0.1\)).

We observe that the electron entropy per particle decreases significantly from upstream to downstream (Figure~\ref{Fig1}h). In contrast, the particle flux, entropy flux, and their ratio are all approximately conserved across the shock (Figure~\ref{Fig1}i--k).
These results are discussed in detail in Sections~\ref{Result: Toward a statistical analysis} and~\ref{Discussion}.

\subsubsection{Case 2: 2022/02/01}
\label{Case 2: 2022/02/01}
\begin{figure}
\includegraphics[width=1\linewidth]{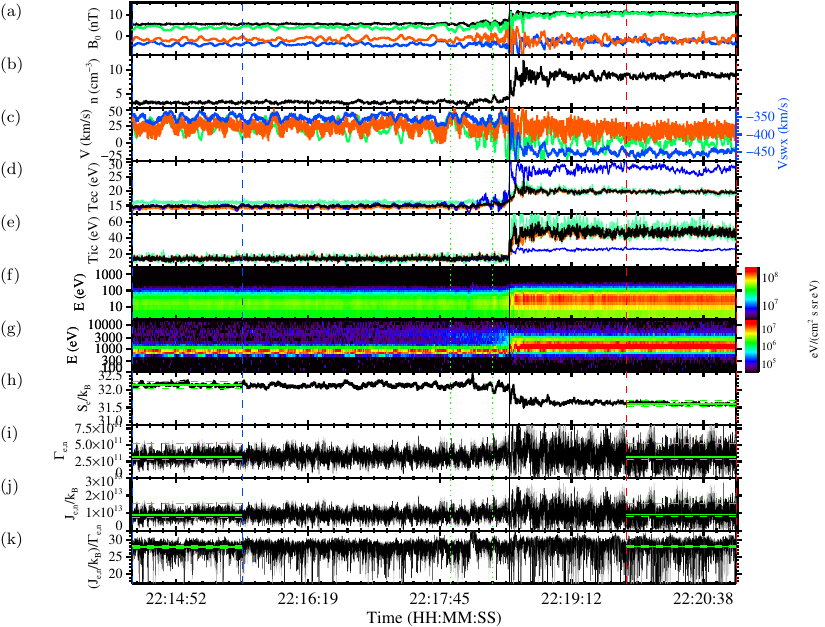}
\caption{\rev{The IP shock observed by MMS on 1 February 2022 at 22:18:36~UT. The format is the same as in Figure~\ref{Fig1}.}}
\label{Fig2}
\end{figure}

\begin{revenv}
\noindent On 1 February 2022 at 22:18:36~UT, MMS observed a quasi-parallel IP shock (Figure~\ref{Fig2}). The transition is more extended than in Case~1, with low-frequency magnetic fluctuations upstream of the ramp and just behind it (Figure~\ref{Fig2}a). The magnetic field magnitude increases by a factor of 1.9 and the density by a factor of 2.8 (Figures~\ref{Fig2}a and~\ref{Fig2}b).

The electron core temperature increases from 14.7 to 19.8~eV and is nearly isotropic downstream (Figure~\ref{Fig2}d). The proton core temperature measured by FPI/DIS increases from 13.7 to 46.5~eV; the upstream value is overestimated (4.0~eV in OMNI). Ions of a few keV are observed upstream close to the ramp (Figure~\ref{Fig2}g). The upstream betas are \(\beta_{e,\rm up}\approx0.56\) and \(\beta_{i,\rm up}\approx0.15\).

With the same analysis as in Case~1, we obtain \(\theta_{Bn}=34.6\pm4.0^\circ\), a shock speed of 489~km~s\(^{-1}\), \(M_{\rm A}=2.18\), and \(M_{\rm ms}=1.94\pm0.29\) (\(2.19\pm0.19\) with the momentum balance), above the first critical Mach number (\(M_{\rm cr1}=1.6\pm0.1\)).

As in Case~1, the electron entropy per particle decreases, by \(0.53\pm0.09\,k_B\) (Figure~\ref{Fig2}h), whereas the particle flux, the entropy flux, and their ratio show no change larger than their uncertainty (Figures~\ref{Fig2}i--k).

We compared the results of these two examples with those obtained from the other MMS spacecraft. A separate calculation gives nearly the same \(\Delta S_e/k_B\) with different spacecraft: \(-0.34\), \(-0.37\), \(-0.37\), and \(-0.36\) (MMS1 to MMS4) for 2018/01/08, and \(-0.52\), \(-0.51\), and \(-0.52\) (MMS1 to MMS3) for 2022/02/01. The values used in this paper are \(-0.36\) (MMS4) and \(-0.53\) (MMS1), respectively. The separation between the spacecraft was 15--24~km for 2018/01/08 and 17--27~km for 2022/02/01.
\end{revenv}

\section{Results}
\label{Result: Toward a statistical analysis}
\begin{figure}
\includegraphics[width=0.88\linewidth]{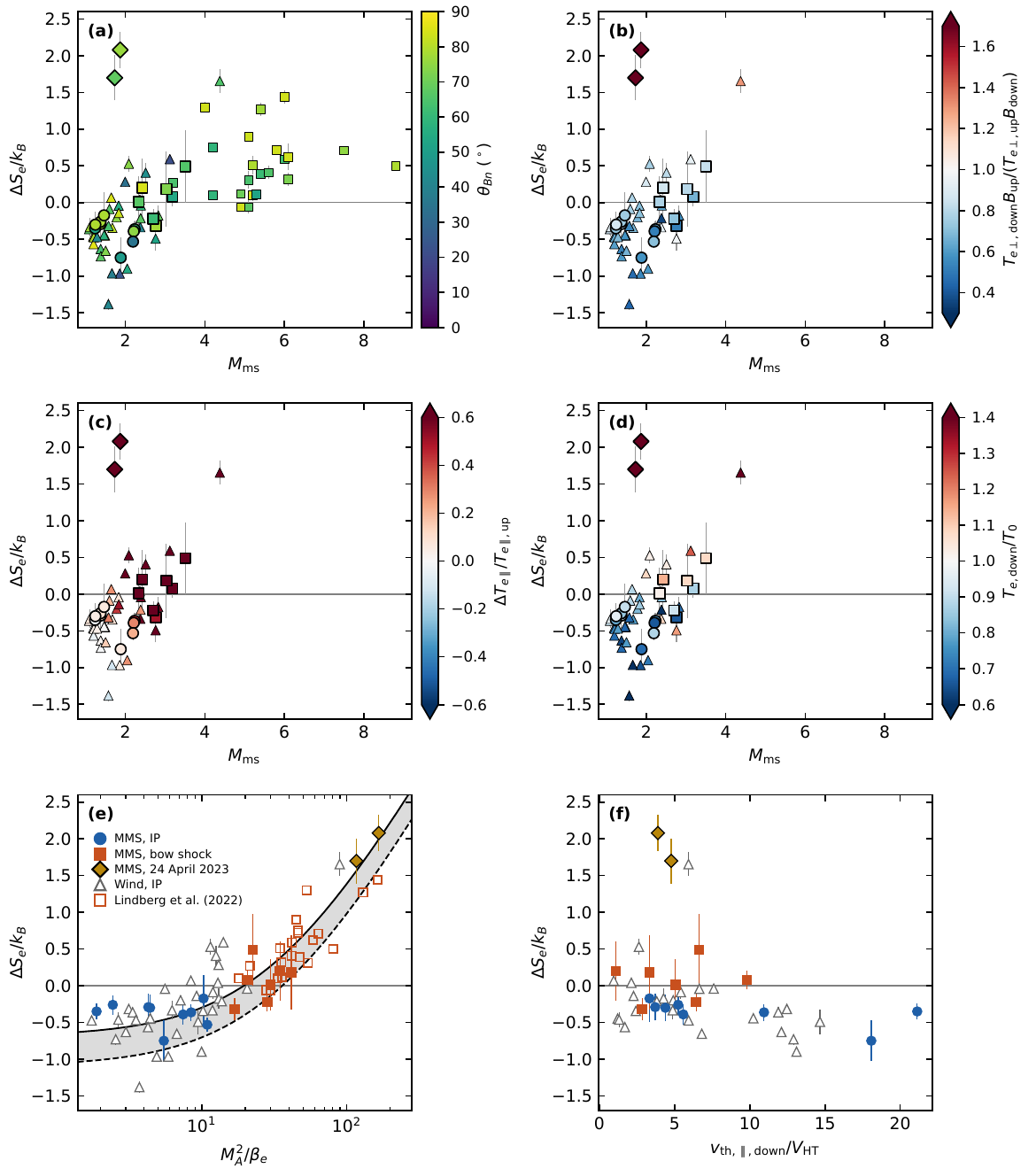}
\caption{\rev{Electron entropy variation \(\Delta S_e/k_B\) for the MMS and Wind shocks. Circles: IP shocks observed by MMS (measured distribution functions). Triangles: IP shocks observed by Wind (plasma moments). Diamonds: bow-shock crossings of 24 April 2023. Squares: other bow-shock crossings, analyzed here (large with thick edges in (a)--(d), filled in (e) and (f)) or by \citeA{lindberg_electron_2022} (small with thin edges in (a), open in (e)). The bars for the MMS events are the uncertainties of Table~\ref{tab:mms_shocks}.
(a): As a function of \(M_{\rm ms}\) (momentum balance), with the points color-coded by \(\theta_{Bn}\).
(b), (c), and (d): Same as (a), with the points color-coded by the increase in perpendicular temperature relative to that of the magnetic field, the relative variation of the parallel temperature, and the ratio of the downstream temperature to \(T_0\) (Equation~\ref{eq:T0}), respectively. The color scales are saturated.
(e): As a function of \(M_A^2/\beta_e\), the ratio of the kinetic energy of an incident proton to the upstream electron temperature. Lines: order of magnitude given by Equation~\ref{eq:compet} (not a fit), with \(\alpha=0.03\), typical of our events, and compression ratios of 2 (solid) and 3 (dashed).
(f): As a function of \(v_{{\rm th},\parallel,{\rm down}}/V_{\rm HT}\) for quasi-perpendicular shocks.}}
\label{Fig3}
\end{figure}

\begin{revenv}
\subsection{Relation With the Shock Strength}

\textbf{Mach number.} Figure~\ref{Fig3}a shows that \(\Delta S_e\) generally increases with the magnetosonic Mach number, consistent with \citeA{lindberg_statistical_2025-1}. For the complete sample of 73 events, including the 22 bow shocks of \citeA{lindberg_electron_2022}, the Pearson and Spearman coefficients are \(r=0.55\) and \(\rho=0.70\). In the following, we consider only the 51 MMS and Wind events analyzed here (\(r=0.45\), \(\rho=0.49\)).

The two bow-shock crossings of 24 April 2023 clearly depart from this trend. They have low Mach numbers (\(M_{\rm ms}=1.7\) and 1.9) but the largest entropy increases (\(+1.70\) and \(+2.08\,k_B\)). They occurred in a magnetic cloud with a very low \(\beta_e\) (0.02--0.03) and are discussed in Section~\ref{sec:heat}. Without them, \(r=0.65\) and \(\rho=0.52\) (49 events), and removing any other single event gives \(r=0.52\)--0.67. The strongest shocks have a large influence: after also removing the five events with the highest \(M_{\rm ms}\), \(r=0.33\) and \(\rho=0.35\) (44 events). The correlation is found with both estimates of the Mach number (\(r=0.73\) with \(M_{\rm ms}^{\rm mass}\) and 0.64 with \(M_{\rm ms}^{\rm mom}\), for the 47 MMS and Wind events for which both are available).

For \(M_{\rm ms}<2\), \(\Delta S_e\) is negative for 26 of 30 events, without a significant dependence on \(M_{\rm ms}\); the exceptions are the two crossings of 24 April 2023 and two Wind events. It is negative for 11 of 16 events with \(2\leq M_{\rm ms}<3\) and for none of the 5 events above 3 (2 of 27 with the bow shocks of \citeA{lindberg_electron_2022}). The correlation thus mainly reflects a change from predominantly negative to predominantly positive values, and not a proportionality. The positive values above \(M_{\rm ms}\sim3\) agree with previous studies of the bow shock \citep{parks_entropy_2012,lindberg_electron_2022,lindberg_statistical_2025-1}.

\textbf{Weak IP shocks.} \(\Delta S_e\) is negative for all nine IP shocks observed by MMS, with a mean of \(-0.38\pm0.06\,k_B\) and a median of \(-0.35\,k_B\). The uncertainty range includes zero only for 2022/01/18 (\(-0.17\pm0.32\,k_B\)). Before the exclusions of Section~\ref{sec:selection}, \(\Delta S_e\) was negative for 11 of the 12 IP shocks. The exception is 2026/01/19 (\(+0.80\,k_B\)), which is also the strongest (\(M_{\rm ms}=3.7\)). \(\Delta S_e\) is also negative for 26 of the 33 IP shocks observed by Wind. The nine MMS IP shocks alone do not show the trend with \(M_{\rm ms}\) (\(r=-0.52\), \(p=0.16\)), over their limited range \(M_{\rm ms}=1.2\)--2.2. The 18 MMS events together show it when the two crossings of 24 April 2023 are excluded (\(r=0.61\), \(p=0.012\), 16 events). The trend is therefore established only by the comparison of weak and stronger shocks.

\textbf{Bow-shock crossings.} For the nine crossings, \(\Delta S_e\) is negative for two and positive for seven. The uncertainty range reaches zero for five of the seven positive values, all except those of 24 April 2023.

\textbf{Shock geometry and shock type.} \(\Delta S_e\) is not correlated with \(\theta_{Bn}\) (\(r=0.15\)). Without the crossings of 24 April 2023, the correlation with \(M_{\rm ms}\) is found for both quasi-perpendicular (\(r=0.68\), 40 events) and quasi-parallel shocks (\(r=0.74\), 9 events). The partial rank correlation is 0.60 with \(M_{\rm ms}\) at fixed \(\theta_{Bn}\) and 0.38 with \(\theta_{Bn}\) at fixed \(M_{\rm ms}\), so that a weaker dependence on the geometry is not excluded. The seven other bow-shock crossings (\(M_{\rm ms}=2.3\)--3.5) and the eight Wind IP shocks with \(2.3<M_{\rm ms}<3.5\) both show variations of either sign. Our sample does not separate an effect of the shock type from that of the Mach number.

\textbf{Incident ion energy.} For electrons, another natural quantity is the ratio of the kinetic energy of an incident proton to the upstream electron temperature,
\begin{equation}
\frac{m_pU_1^2}{2k_BT_e}\simeq\frac{M_A^2}{\beta_e}=\frac{m_p}{m_e}M_{\rm th}^2,
\label{eq:energy}
\end{equation}
where \(U_1\) is the normal upstream speed in the shock frame and \(M_{\rm th}=U_1/\sqrt{2k_BT_e/m_e}\) is the electron thermal Mach number. We use the left-hand side, with the core electron temperature. \citeA{lindberg_statistical_2025-1} found that the electron entropy variation at the quasi-perpendicular bow shock depends on \(\beta_e\), \(M_A\), and \(M_{\rm th}\).

\(\Delta S_e\) increases with this quantity (Figure~\ref{Fig3}e). The correlation with its logarithm is \(r=0.78\) and \(\rho=0.71\) for the 51 MMS and Wind events, and \(r=0.83\) and \(\rho=0.86\) with the 22 bow shocks of \citeA{lindberg_electron_2022}. The crossings of 24 April 2023 are no longer outliers. Without them, the correlation (\(r=0.66\), \(\rho=0.67\)) is similar to that with \(M_{\rm ms}\). \(\Delta S_e\) is negative for 27 of the 28 events with \(M_A^2/\beta_e<10\), for 12 of 22 events between 10 and 30, and for none of the 23 events above 30. The correlation is also found for the 18 MMS events alone (\(r=0.81\), \(\rho=0.75\)), and remains without the crossings of 24 April 2023 (\(r=0.63\), \(p=0.009\), 16 events). It is not found within the nine IP shocks or within the seven bow-shock crossings of 2015--2020 taken separately. For the Wind events, \(T_e\) enters both quantities, but this does not by itself explain the correlation, which remains with \(\ln U_1^2\) alone (\(r=0.73\) for the 51 events). The correlations for all subsets are given in Table~S4.

\subsection{Relation With Electron Heating}

We compare the downstream electron temperature with
\begin{equation}\label{eq:T0}
T_0
=\frac{2}{3}
\left(
\frac{B_{\rm down}}{B_{\rm up}}
\right)
T_{{\rm e},\perp,{\rm up}}
+
\frac{1}{3}
T_{{\rm e},\parallel,{\rm up}},
\end{equation}
that is, the temperature expected if the first adiabatic invariant is conserved (\(T_{{\rm e},\perp}\) proportional to \(B\)) and \(T_{{\rm e},\parallel}\) does not change (Figure~\ref{Fig3}d). We call the heating sub-adiabatic if \(T_{\rm e,down}<T_0\) and super-adiabatic if \(T_{\rm e,down}>T_0\). We count only the MMS events here, because \(\Delta S_e\) is calculated from the temperature for the Wind events. The heating is sub-adiabatic for all 11 MMS shocks with \(\Delta S_e<0\) (nine IP shocks and two bow-shock crossings). It is super-adiabatic for six of the seven shocks with \(\Delta S_e>0\), although one of them (2018/04/20 at 08:05~UT) is within about 2\% of \(T_0\). The exception, 2020/11/12 at 11:44~UT, has a variation compatible with zero.

For the shocks with \(\Delta S_e<0\), the heating deficit is primarily a perpendicular-heating deficit (Figure~\ref{Fig3}b). The perpendicular temperature increases less than the magnetic field for all nine MMS IP shocks and for all 31 Wind shocks with \(M_{\rm ms}<3\). The parallel temperature increases by less than 50\% for the MMS IP shocks, and strongly at the shocks with the largest positive \(\Delta S_e\) (Figure~\ref{Fig3}c).

For quasi-perpendicular shocks, \(\Delta S_e\) also tends to decrease with the ratio \(v_{{\rm th},\parallel,{\rm down}}/V_{\rm HT}\) (Figure~\ref{Fig3}f), where \(v_{{\rm th},\parallel}=\sqrt{2k_BT_{{\rm e},\parallel}/m_e}\) is the parallel electron thermal speed and \(V_{\rm HT}\) is the de Hoffmann--Teller transformation speed along the shock surface. This relation is weak (\(r=-0.31\), \(p=0.05\); \(\rho=-0.40\), \(p=0.01\); 42 events). We discuss it in Section~\ref{sec:whydec}.

\subsection{Comparison of the Kinetic and Moment-Based Estimates}

Both estimates of \(\Delta S_e\) are available for the MMS events. With \(\gamma_{\rm eff}=5/3\), they have the same sign for all nine IP shocks. The moment-based value differs from the kinetic value by \(-0.08\,k_B\) on average (rms 0.11) with the total electron temperature, and by less than \(0.01\,k_B\) (rms 0.03) with the core temperature. For the seven bow-shock crossings of 2015--2020, whose \(\Delta S_e\) is mostly smaller than its uncertainty, the signs agree for only 4 (total) or 5 (core) events. For the two crossings of 24 April 2023, the moments also give a large increase: \(+1.47\) and \(+1.94\,k_B\) with the core temperature, compared with \(+1.70\) and \(+2.08\,k_B\) from the distributions. They are also positive with the total temperature. The moments are therefore reliable for the sign when the variation is clearly nonzero, but not for small variations.

For the seven IP shocks observed by both spacecraft (Table~S2), \(\Delta S_e\) is negative with both methods. The difference between Wind and MMS is \(-0.07\,k_B\) on average (rms 0.14, maximum 0.20).

The Wind values depend on the choice of \(\gamma_{\rm eff}\). Among the 22 Wind events with \(M_{\rm ms}<2\), 16, 18, 20, 21, and 21 have \(\Delta S_e<0\) for \(\gamma_{\rm eff}=1.4\), 1.5, \(5/3\), 1.8, and 2, respectively, and the correlation with \(M_{\rm ms}\) for all Wind events decreases from 0.81 to 0.49 over this range. We use the core electron temperature, which gives the best agreement with the kinetic values for the MMS IP shocks. With the total temperature, \(\Delta S_e\) is negative for 31 of the 33 Wind events, and the correlation with \(M_{\rm ms}\) decreases from 0.69 to 0.34. The negative sign at low Mach number is therefore robust, whereas the positive Wind values at high Mach number are less certain.

\subsection{Entropy Flux}
\label{sec:flux}

Figure~\ref{fig:flux} shows \(\Delta(J_{e,n}/\Gamma_{e,n})\) for the 18 MMS shocks, with the uncertainties described in Section~\ref{sec:selection}.

For the nine IP shocks, the variation never exceeds twice its uncertainty. The weighted mean is
\begin{equation}
\Delta\left(\frac{J_{e,n}}{\Gamma_{e,n}}\right)=-0.08\pm0.11\,k_B ,
\label{eq:meanflux}
\end{equation}
whereas the mean \(\Delta S_e\) is \(-0.38\pm0.06\,k_B\). On average, the entropy flux per electron thus appears conserved across the weak IP shocks, and the decrease in \(S_e\) is compensated by the non-convective term of Equation~\ref{eq:ratio}. The arithmetic mean (\(-0.02\pm0.13\,k_B\)) and the median (\(-0.01\,k_B\)) give the same result. This holds on average only, because the uncertainty for a single event is comparable to \(|\Delta S_e|\).

The bow-shock crossings behave differently. For the seven crossings of 2015--2020, the weighted mean is \(+0.62\pm0.15\,k_B\). The values are significantly larger than those of the IP shocks (Mann--Whitney test on the two samples, \(p=0.008\)). The arithmetic mean is \(+0.77\pm0.25\,k_B\) and the median \(+0.57\,k_B\). The increase is larger for the two crossings of 24 April 2023 (\(+2.1\) and \(+2.3\,k_B\)).

Nine crossings are too few to show that this increase is systematic, and we therefore examined 33 crossings on the same six days (Text~S3 of the Supporting Information). The variation is positive for 29 of them, and its daily mean is positive on all six days. The finite resolution of FPI can also produce an apparent increase. We estimated it by applying this resolution to downstream distributions predicted from the upstream ones with Liouville\textquoteright s theorem. It is about \(0.15\,k_B\) on average for the seven crossings of 2015--2020 and \(0.4\,k_B\) for those of 24 April 2023, much smaller than the measured increases, and at most \(0.05\,k_B\) for the IP shocks.

The variation also tends to increase with the shock strength (\(r=0.30\), \(p=0.2\), with \(M_{\rm ms}\) and 0.78 with \(\ln(M_A^2/\beta_e)\) for the 18 events; 0.62 and 0.59 without the crossings of 24 April 2023). However, no significant relation is found within the IP shocks alone or within the seven bow-shock crossings alone. Our data therefore do not separate an effect of the shock strength from an effect of the type of shock.

\end{revenv}

\begin{figure}
\centering\includegraphics[width=0.6\linewidth]{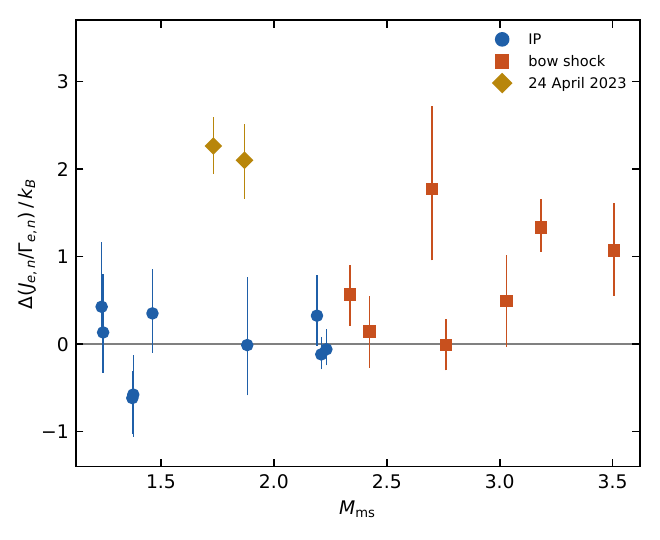}
\caption{\rev{Variation of the electron entropy flux per electron, \(\Delta(J_{e,n}/\Gamma_{e,n})\), between upstream and downstream for the 18 MMS shocks, as a function of \(M_{\rm ms}\). For each shock, the calculation was repeated 3000 times with random changes of the uncertain quantities (\ref{app:proc}). The symbol is the median of the results, and the bar contains 68\% of them (16--84\% range).}}
\label{fig:flux}
\end{figure}

\section{Discussion}
\label{Discussion}
\begin{figure}
\includegraphics[width=1\linewidth]{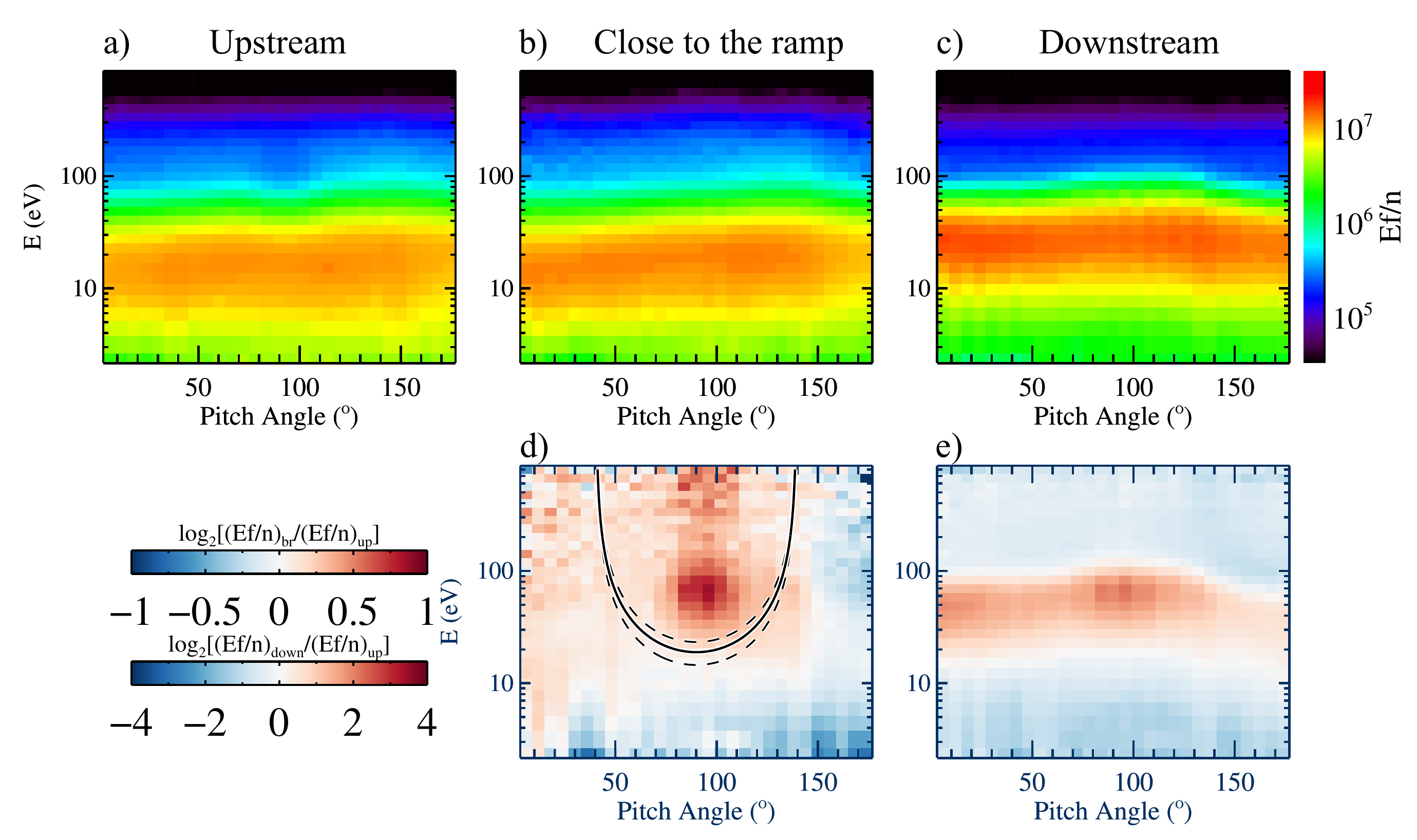}
\caption{Electron distribution of the IP shock presented in Figure \ref{Fig1}.
(a): Electron flux in the pitch-angle ($^\circ$) and energy (eV) plane, averaged over the upstream interval \rev{(left of the blue dashed line in Figure} \ref{Fig1}).
(b): Same as (a), averaged over \rev{an interval close to the ramp (from 8 to 1~s before it)}.
(c): Same as (a) and (b), averaged over the downstream interval \rev{(right of the red dashed line in Figure} \ref{Fig1}).
(d): Electron flux in the pitch-angle ($^\circ$) and energy (eV) plane, averaged over the interval before the ramp and normalized by the upstream interval, i.e., (b) divided by (a).
The three theoretical electron-reflection boundaries are shown.
The three curves correspond to $\Delta\varphi=20$, 26, and 32~V, spanning the measured NIF cross-shock potential, $\Delta\varphi=26\pm6$~V \citep{hanson_cross-shock_2019}. The theoretical boundaries are derived in the HT frame and are shown here in the spacecraft frame as approximate references\rev{.}
(e): Same as (d) for the downstream interval, i.e., (c) divided by (a). \rev{In all panels, the energy flux is divided by the electron density of the interval. Panels (d) and (e) show the base-2 logarithm of the ratio.}
}
\label{Discussion_fig}
\end{figure}

\begin{revenv}

To the best of our knowledge, we show statistically for the first time that the electron entropy per particle mostly decreases across weak IP shocks. This decrease is associated with sub-adiabatic electron heating. This is consistent with previous Wind studies, which found modest core electron heating at weak IP shocks and stronger heating at stronger shocks \citep{wilson_electron_2019,wilson_electron_2019-1,wilson_electron_2020}, with perpendicular heating dominating at the weakest shocks \citep{feldman_electron_1983}.

\subsection{Entropy per Particle}\label{sec:whydec}\label{sec:heat}

In a stationary collisionless shock, \(f_e\) is constant along electron trajectories. The downstream entropy per particle is then an average of \(-\ln f_e\) over the electrons that reach the downstream region, each weighted by the ratio of its upstream to downstream normal velocities \citep{gedalin_evolution_2026}. Reflection and transmission select these electrons \citep{leroy_theory_1984,wu_fast_1984,burgess_collisionless_2015}. The entropy per particle decreases if those of the dense core, for which \(f_e\) is large, contribute most, and increases if those of the tail do.

\textbf{Comparison with a simple model.} We tested this with a model in which upstream electrons conserve their magnetic moment and total energy across the shock (\ref{app:model}), applied to the upstream distributions measured on 2018/01/08 and 2022/02/01. The entropy per particle of the transmitted electrons decreases for small cross-shock potentials, but by at most 0.17 and \(0.19\,k_B\), compared with the measured 0.36 and \(0.53\,k_B\). The model also gives too few downstream electrons, because part of velocity space cannot be reached directly from upstream, although it is populated in the observations. Filling this region with a plateau gives a sufficient decrease, but the result depends strongly on this assumption. Reflection and acceleration alone thus explain at most part of the decrease.

\textbf{Potential, reflection, and filling.} Three effects compete in this model. The cross-shock potential alone increases the entropy per particle, because the acceleration reduces the contribution of the slow electrons of the core. The magnetic compression, which reflects electrons with a large magnetic moment, mainly energetic ones, generally lowers it. The filling of the region that is not accessible from upstream also lowers it, because it adds electrons with a large phase-space density. This region exists only because of the potential, and it grows with it.

For the potentials that give the measured density (13~V for 2018/01/08 and 26~V for 2022/02/01), the electrons that come directly from upstream give no decrease (\(+0.01\) and \(+0.22\,k_B\)). In the model, the decrease then comes from the filling (\(-0.57\) and \(-0.79\,k_B\); \ref{app:model}). Its amplitude depends on the assumed plateau. Without the filling, the model gives a decrease only for potentials below about 12 and 14~V, and this threshold increases with the magnetic compression.

This threshold may favor a decrease at weak shocks. As the Mach number increases, the magnetic compression saturates (at most 4), whereas the potential continues to increase with the energy of the incident ions \citep{schwartz_electron_1988}. The normalized potential is also lower at IP shocks than at the bow shock \citep{lindberg_statistical_2025}. However, this applies only to the electrons that come directly from upstream. With the plateau, the model gives a decrease for all the potentials tested (up to 40~V). It therefore does not explain by itself the change of sign with the Mach number, which may also depend on how the region is filled.

\textbf{Comparison with earlier calculations.} In test-particle calculations, \citeA{gedalin_evolution_2026} found only small variations of the electron entropy per particle, of either sign (at most about \(0.06\,k_B\)), much smaller than the mean decrease of \(0.38\,k_B\) at our IP shocks. They related the decrease to the acceleration of electrons across the shock front. In their calculations, all electrons come from upstream, and electron reflection is not discussed. In our model of two IP shocks, in contrast, the potential alone increases the entropy per particle, reflection generally lowers it, and the observed decrease requires electrons that do not come directly from upstream.

The opposite effect of the potential may come from the bulk speed of the upstream electrons in the HT frame, compared with their thermal speed. In the calculation of \citeA{gedalin_evolution_2026} that gives a decrease, it is about 2.5 times the thermal speed, partly because of the reduced ion-to-electron mass ratio of 100. The electrons then form a beam, and the potential accelerates them all in a similar way. At our two shocks, in contrast, it is only about 10\% of the thermal speed. Many electrons of the core then enter the shock slowly. The potential accelerates them the most, which reduces their contribution to the downstream density. The conditions are thus different, and our results do not contradict the theory.

\textbf{Observed reflected electrons.} Figure~\ref{Discussion_fig} shows the electron flux, normalized by the density, for the shock of 2018/01/08. Close to the ramp, it is higher than upstream around a pitch angle of 90\(^\circ\), mainly between about 40 and 100~eV (Figure~\ref{Discussion_fig}d). This increase lies in the region where reflected electrons are expected from conservation of energy and of the first adiabatic invariant (above the black curves). The boundary of this region is defined in the HT frame, whereas the distributions are shown in the spacecraft frame. The change of frame shifts it only by a few degrees and by up to about 10~eV, because the transformation speed is much smaller than the speed of these electrons (Text~S1 of the Supporting Information). The boundary also uses the potential of the normal-incidence frame; the potential in the HT frame is generally smaller, which would move the boundary to lower energies. The observed increase thus remains inside the region. This indicates that reflection occurs at this shock and may contribute to the decrease.

The relation with \(v_{{\rm th},\parallel,{\rm down}}/V_{\rm HT}\) (Figure~\ref{Fig3}f) is indirect evidence of a redistribution of electrons: when this ratio is large, downstream electrons may come from other locations along the shock surface.

\textbf{Compression and heating.} The measured values can also be described without specifying the kinetic processes. For distributions close to a Maxwellian, Equation~\ref{eq:dSmom} with \(\gamma_{\rm eff}=5/3\) shows that \(\Delta S_e\) is the sum of a positive term, due to heating, and a negative term, due to compression. The electron heating is related to the energy of the incident ions, both at the bow shock \citep{thomsen_strong_1987} and at our Wind IP shocks (\(r=0.93\), and \(r=0.77\) without the strongest event). At the bow shock, the cross-shock potential is also related to this energy \citep{schwartz_electron_1988}. If \(k_B\Delta T_e=\alpha\,m_pU_1^2/2\), then
\begin{equation}
\frac{\Delta S_e}{k_B}\simeq\frac{3}{2}\ln\left(1+\alpha\frac{M_A^2}{\beta_e}\right)-\ln\frac{n_2}{n_1}.
\label{eq:compet}
\end{equation}
In our sample, \(\alpha\) is typically about 0.03 (0.02--0.06 for the central half of the events). For compression ratios of 2 to 3, this order-of-magnitude relation predicts a change of sign for \(M_A^2/\beta_e\) of about 20 to 35, close to the range where both signs are observed. The two lines in Figure~\ref{Fig3}e show this relation for \(\alpha=0.03\). They follow the general trend, but the points are more scattered than the interval between them. Since \(\alpha\) is estimated from our events, this is not an independent test.

For given upstream conditions, \(M_A^2/\beta_e\) increases as \(M_{\rm ms}^2\). At weak shocks, heating is therefore too small to compensate for compression, and \(\Delta S_e<0\), whereas it dominates at stronger shocks. Shocks with a very low \(\beta_e\) should depart from this trend, as observed for the two crossings of 24 April 2023: their Mach numbers are only 1.7 and 1.9, but \(M_A^2/\beta_e\) is 120 and 170, and \(\Delta S_e\) is strongly positive.

The change of sign around \(M_{\rm ms}\sim2.5\)--3 is thus not a threshold at which a new process appears, but the range in which compression and heating have comparable effects for the typical parameters of our sample. It is not the first critical Mach number, since the shocks of 2018/01/08 and 2022/02/01 are both above it and have \(\Delta S_e<0\).
\end{revenv}

\begin{revenv}

\subsection{Entropy Flux}\label{sec:discflux}

\textbf{IP shocks.} The entropy flux per electron appears conserved on average across the weak IP shocks (\(-0.08\pm0.11\,k_B\)), as expected for a stationary, one-dimensional collisionless shock \citep{parks_entropy_2012,gedalin_evolution_2026}.

\textbf{Bow shock.} The entropy flux per electron is not conserved on average across Earth's bow shock. The model of \citeA{gedalin_evolution_2026}, which describes a stationary, one-dimensional, collisionless shock without dissipation, is therefore not sufficient, or not suited, for this real case. This does not contradict the theory, but indicates that its assumptions are not all satisfied there. The increase can result from a nonstationary shock, from transport along its surface, or from entropy production.

Two observations slightly favor nonstationary or multidimensional effects. First, the strongest IP shocks do not show this increase. For the four IP shocks with \(M_{\rm ms}=1.9\)--2.2, the weighted mean variation is \(-0.05\pm0.13\,k_B\). The only stronger IP shock observed by MMS (2026/01/19, \(M_{\rm ms}=3.7\)) does not show an increase either (\(-0.4\,k_B\)), but this is only an indication, because this event was excluded for its strong background. The increase thus does not seem to appear at stronger IP shocks, but this must be verified with more events at high Mach number. IP shocks are also closer to a planar shock at the scale of our observations, whereas the bow shock is curved and moves. Second, the amplitude of the increase varies by about \(0.3\,k_B\) between nearby bow-shock crossings with similar solar wind, whereas spacecraft separated by 10--34~km typically agree within about \(0.1\,k_B\). However, measurement uncertainty may explain part of this variability, the MMS separation is too small to test these effects at large scales, and the bow shocks also have higher Mach numbers than most of our IP shocks.

Entropy production by wave--particle interactions cannot be excluded either. \citeA{lindberg_statistical_2025-1} reported moderate positive correlations between the electron entropy variation and the normalized electric-field wave power in the shock foot and ramp.
\end{revenv}

\section{Conclusions}

We present the first statistical study of electron kinetic entropy across weak interplanetary shocks, combining MMS and Wind observations. \rev{Nine bow-shock crossings analyzed here and previous bow-shock measurements are used for comparison.} The main results are as follows:

\begin{enumerate}
    \item \rev{The electron entropy per particle decreases across all nine weak IP shocks observed by MMS that we retained, by \(0.38\,k_B\) on average, and across 26 of the 33 IP shocks observed by Wind. For one MMS event, the uncertainty range includes zero. For the nine bow-shock crossings analyzed here, it increases for seven and decreases for two, but the uncertainty range reaches zero for five of the seven increases. These crossings have higher \(M_A^2/\beta_e\) than the MMS IP shocks (17--166, compared with 2--11). All except the two crossings of 24 April 2023 also have higher \(M_{\rm ms}\) (2.3--3.5, compared with 1.2--2.2).}

    \item \rev{The variation increases with the magnetosonic Mach number, from predominantly negative to predominantly positive values, with a broad transition around \(M_{\rm ms}\sim2.5\)--3. It also increases with the ratio of the incident ion energy to the upstream electron temperature, \(M_A^2/\beta_e\), which also describes two bow-shock crossings with a low Mach number, a very low \(\beta_e\), and a strong entropy increase. The correlation with \(M_A^2/\beta_e\) is also found for the 18 MMS events alone (\(r=0.81\)). These trends are established by the comparison of weak and stronger shocks, and are not found within the MMS IP shocks alone.}

    \item \rev{The decrease is associated with sub-adiabatic electron heating, primarily a perpendicular-heating deficit. We applied a simple model of magnetic reflection and acceleration by the cross-shock potential to 2018/01/08 and 2022/02/01. In this model, the electrons that come directly from upstream give at most part of the decrease, and none for the potentials that give the measured density. The decrease then comes from electrons that do not come directly from upstream, and depends on how they fill velocity space.}

    \item \rev{On average, the entropy flux per electron appears conserved across the weak IP shocks (\(-0.08\pm0.11\,k_B\)), as expected for stationary, one-dimensional collisionless shocks. In contrast, the variation is positive for eight of the nine bow-shock crossings: it is \(+0.62\pm0.15\,k_B\) on average for the seven crossings of 2015--2020, and larger (\(+2.1\) and \(+2.3\,k_B\)) for the two crossings of 24 April 2023, which have a very low \(\beta_e\). A stationary, one-dimensional description without dissipation is thus not sufficient at Earth\textquoteright s bow shock. Our observations slightly favor nonstationary or multidimensional effects, but dissipation cannot be excluded. More IP shocks at high Mach number are needed to verify whether the flux is also conserved there.}
\end{enumerate}

\rev{These results provide new constraints on how electron entropy can vary across collisionless shocks.}

\appendix
\section{Details of the Data Processing}
\label{app:proc}
\begin{revenv}
\textbf{Variation of the intervals.} For MMS, we shifted the center of each interval by 0, \(\pm25\), and \(\pm50\%\) of its duration, and multiplied its duration by 0.5, 1, and 1.5. This gives 15 variants upstream and 15 downstream, and \(\Delta S_e\) was calculated for all pairs. We did not use the variants that enter the ramp or the region just before it, extend beyond the data, or contain fewer than three distributions. For Wind, we used five variants on each side: the original interval, its first half, its second half, the interval extended by half its duration, and the interval shifted by half its duration, the last two away from the shock. The uncertainty is half the 16--84\% range of the 25 values of \(\Delta S_e\), combined in quadrature with the statistical uncertainty obtained by resampling the data within the intervals.

\textbf{Tests of \(\Delta S_e\).} For each MMS event, we (i) varied the intervals as described above, (ii) removed the first one or two energy channels and reconstructed the missing part with either a flat distribution or a Maxwellian, (iii) varied the phase-space density of the reconstructed part by \(\pm40\%\), independently upstream and downstream, and (iv) varied the spacecraft potential by up to \(\pm20\%\) by the same factor on both sides, and by up to \(\pm10\%\) independently. For the nine IP shocks, the sign is unchanged in all of these tests, with one exception. For 2022/01/18 (\(\Delta S_e=-0.17\,k_B\)), independent changes of the potential give values between \(-0.49\) and \(+0.04\,k_B\).

For the nine bow-shock crossings, the sign is unchanged in these tests for seven. It can change for the two crossings with the smallest variations, 2018/04/20 at 08:05 (\(+0.01\,k_B\)) and 2020/11/12 at 11:44 (\(+0.08\,k_B\)). For 2018/04/20 at 08:13, only one upstream variant could be used, so that test (i) is less complete. For four crossings, the uncertainty in Table~\ref{tab:mms_shocks} (0.35--0.51\(\,k_B\)) is larger than the changes found in these tests, because the low-energy correction dominates it (Section~\ref{Processing of MMS Data}).

The unmeasured low-energy part contains at most 5.5\% of the density for the IP shocks and 6.1\% for the bow-shock crossings of 2015--2020. If only its entropy contribution is changed by \(\pm40\%\), independently on each side, the sign can change for four of the nine IP shocks and for five of these seven crossings. We consider this test an extreme limit, because this contribution is not independent of the density. When both are varied together (test iii), the sign is preserved for all events except 2018/04/20 at 08:05.

\textbf{Core temperatures and ion energy range.} The energy ranges were chosen to contain the electron core and the solar-wind proton beam, and were checked for each event. For electrons, we use the same upper limit for all shocks of a given type: 100~eV for the IP shocks, and 300~eV for the bow-shock crossings, whose downstream electrons are hotter. Downstream, these ranges contain at least 96\% of the measured electron density for the IP shocks, 99\% for the bow-shock crossings of 2015--2020, and 93 and 98\% for those of 24 April 2023. For the upstream ions, the range is chosen separately for each event. These choices affect only the core temperatures and the Mach numbers. \(\Delta S_e\) does not depend on them, because it is calculated from the electrons at all measured energies.

\textbf{Uncertainty on the entropy flux.} For each event, we repeated the calculation of \(\Delta(J_{e,n}/\Gamma_{e,n})\) 3000 times. Each time, we randomly changed the quantities that are uncertain: the shock normal (by about 10\(^\circ\)), the velocity jump that gives the flow speed in the shock frame (by about 15~km~s\(^{-1}\)), \(\Delta S_e\), and the measured fluxes (according to their scatter within the intervals). The velocity jump was taken from either the electrons or the ions. Calculations in which the flow speed changed sign, or fell below 25\% of the value obtained with the ions, were not used. The value given for each event is the median of these calculations, and the bar in Figure~\ref{fig:flux} contains 68\% of them (16--84\% range). For \(\Delta S_e\), we used the uncertainty given in Table~\ref{tab:mms_shocks}. The same calculations give the uncertainties on \(\Gamma_{e,n}\) and \(J_{e,n}\) in Figures~\ref{Fig1} and~\ref{Fig2}. An error on the flow speed changes \(\Gamma_{e,n}\) and \(J_{e,n}\) by nearly the same factor on both sides, so that the uncertainty on their ratio is much smaller.

The electrons below the first energy channel are not measured, and their contribution to the fluxes must be estimated. We compared three estimates: no contribution, a contribution moving at the mean velocity of the measured electrons, and the drifting Maxwellian used in this paper. The results differ by at most \(0.26\,k_B\), which is always smaller than the uncertainty of the event.

\textbf{Photoelectrons.} The signal of photoelectrons generated inside the instrument is subtracted with the FPI model \citep{gershman_spacecraft_2017}, scaled according to the spacecraft potential. Using instead the scaling factors of the FPI moments files changes \(\Delta S_e\) by less than \(0.1\,k_B\) for the IP shocks and by at most \(0.12\,k_B\) for the bow-shock crossings, without changing any sign.

\textbf{Counting statistics.} We redrew the counts of each velocity-space bin from a Poisson distribution. The random error on the interval-averaged \(\Delta S_e\) is less than \(0.001\,k_B\). Low counts also produce a systematic error, because \(f\ln f\) is not linear in \(f\). It amounts to 0.03--0.09\(\,k_B\) in burst mode and at most 0.001\(\,k_B\) in fast mode, and correcting for it makes \(\Delta S_e\) more negative. The scatter of \(J_{e,n}\) between individual distributions is 5--10\%, and it is reduced by averaging.

\textbf{Spin modulation.} The electron bulk velocity measured by FPI contains a modulation at the spacecraft spin period. We subtract the estimate provided in the FPI moments files before computing \(\Gamma_{e,n}\) and \(J_{e,n}\). For some events, a weaker oscillation remains in \(J_{e,n}/\Gamma_{e,n}\) (for example, in Figure~\ref{Fig1}k), and the corresponding scatter is included in the uncertainties. \(S_e\) does not depend on the bulk velocity and is not affected.
\end{revenv}

\section{Electron Transmission Model}
\label{app:model}
\begin{figure}
\centering\includegraphics[width=1\linewidth]{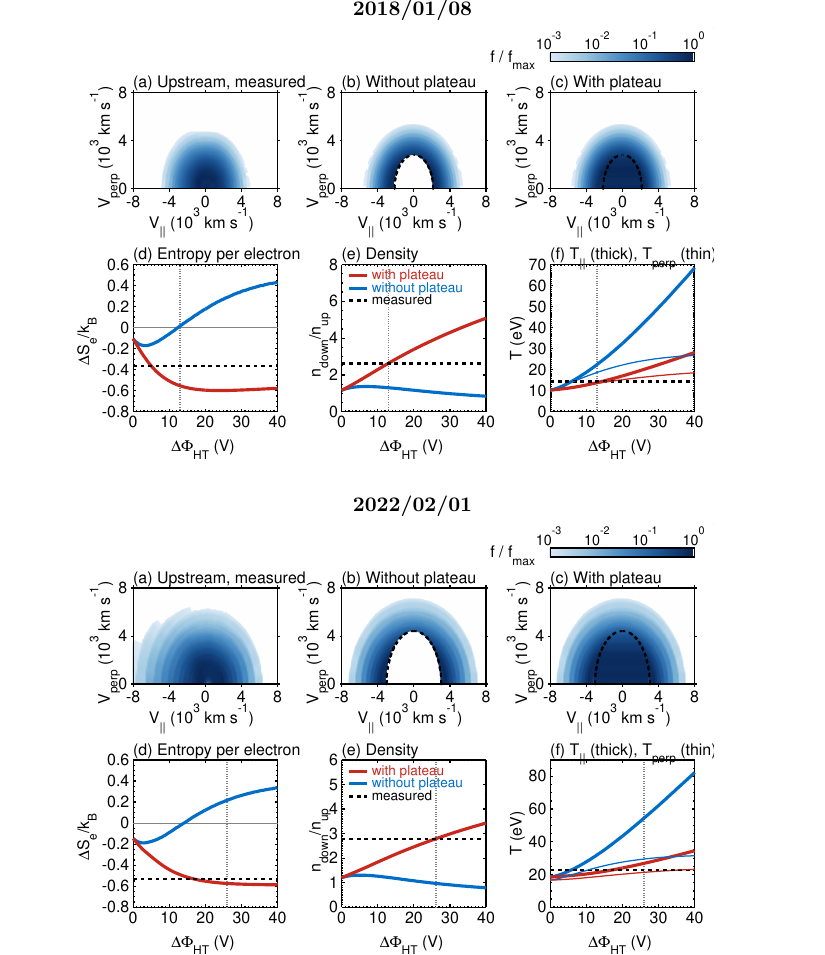}
\caption{\rev{Electron transmission model for 2018/01/08 (top) and 2022/02/01 (bottom), with and without a plateau.
(a): Upstream distribution measured by MMS, in the HT frame, normalized to its maximum.
(b) and (c): Modeled downstream distributions without and with the plateau, for the potential that gives the measured density ratio with the plateau (13 and 26~V, respectively; vertical dotted line in the lower panels). The dashed line is the boundary of the region that is not accessible from upstream.
(d), (e), and (f): Entropy variation, density ratio, and parallel (thick) and perpendicular (thin) temperatures as a function of the cross-shock potential, without (blue) and with (red) the plateau. The dashed lines show the measured values.}}
\label{fig:model}
\end{figure}

\begin{revenv}
The model follows \citeA{leroy_theory_1984}, \citeA{wu_fast_1984}, and \citeA{burgess_collisionless_2015}. It is formulated in the HT frame, in which electrons cross the shock with conservation of their total energy and magnetic moment,
\begin{equation}
\frac{1}{2}m_ev_\parallel^2+\mu B-e\varphi={\rm const},\qquad \mu=\frac{m_ev_\perp^2}{2B}={\rm const}.
\label{eq:mu}
\end{equation}
For given upstream velocities \(v_{\parallel,0}\) and \(v_{\perp,0}\), the downstream velocities are \(v_\perp^2=R\,v_{\perp,0}^2\) and \(v_\parallel^2=v_{\parallel,0}^2-(R-1)v_{\perp,0}^2+2e\Delta\Phi_{\rm HT}/m_e\), where \(R=B_{\rm down}/B_{\rm up}\) and \(\Delta\Phi_{\rm HT}\) is the cross-shock potential in the HT frame. Electrons for which \(v_\parallel^2\) would be negative are reflected. The phase-space density is conserved along the trajectories. The upstream distribution is that measured by MMS, transformed to the HT frame with the mass-flux shock speed and averaged over gyrophase.

A region of the downstream velocity space cannot be reached from upstream (Figure~\ref{fig:model}b). It is empty in the first version of the model. In the second version, it is filled with a plateau, that is, with the phase-space density at the edge of the region (Figure~\ref{fig:model}c). The plateau is an assumption and not a prediction. Both versions assume that the downstream distribution is symmetric around \(v_\parallel=0\) in the HT frame, and \(T_\parallel\) is calculated relative to this velocity. The flux of the transmitted electrons is conserved along their trajectories, but the net particle flux of the symmetric distribution is zero and is not imposed. This has little effect here, because the bulk speed in the HT frame is only about 10\% of the electron thermal speed. \(\Delta S_e\) is the entropy per particle of the modeled downstream distribution minus that of the complete upstream distribution.

\textbf{Case of 2018/01/08} (\(R=2.4\), density ratio 2.6). Without the plateau, the entropy per particle decreases for potentials below about 12~V. The largest decrease is \(-0.17\,k_B\), at 3.5~V, compared with the measured \(-0.36\,k_B\). The downstream density is at most 1.4 times the upstream density, about half of the measured value. The potential above which the entropy increases depends on \(R\): it is about 3.5, 12, 19, and 30~V for \(R=1.5\), 2.4, 3, and 4, respectively. With the plateau, the measured density ratio is obtained for a potential of 13~V. The temperatures are then close to the measured values (\(T_\parallel=13.9\) and \(T_\perp=13.5\)~eV, compared with 14.1 and 15.0~eV), but the decrease is too large (\(-0.55\,k_B\)). About half of the electrons are then in the region that is not accessible from upstream.

\textbf{Case of 2022/02/01} (\(R=1.9\), density ratio 2.8). Without the plateau, the entropy per particle decreases for potentials below about 14~V. The largest decrease is \(-0.19\,k_B\), at 3~V, compared with the measured \(-0.53\,k_B\). The downstream density is at most 1.3 times the upstream density. With the plateau, the measured density ratio is obtained for a potential of 26~V. The decrease (\(-0.57\,k_B\)) is then close to the measured one, but about two thirds of the electrons are in the region that is not accessible from upstream, and the modeled distribution is more anisotropic than observed (\(T_\parallel=26.9\) and \(T_\perp=21.4\)~eV, compared with 22.7 and 22.3~eV).

\textbf{Contributions to \(\Delta S_e\).} For these two potentials (13 and 26~V), we added the effects one after the other. (i) Keeping only the upstream electrons that move toward the shock changes the entropy per particle by \(-0.08\) (2018/01/08) and \(-0.14\,k_B\) (2022/02/01). (ii) The potential alone, without magnetic compression (\(R=1\)), adds \(+0.32\) and \(+0.34\,k_B\). (iii) The magnetic compression, which includes reflection, adds \(-0.23\) and \(+0.02\,k_B\). (iv) The filling by the plateau adds \(-0.57\) and \(-0.79\,k_B\). The total is \(-0.55\) and \(-0.57\,k_B\). The values of (ii) and (iii) depend on the order in which the effects are added.

\textbf{Limits.} First, the model describes only the electrons that come directly from upstream. Without the plateau, it gives too few electrons downstream for these two shocks. This is not possible in the real shock, because quasi-neutrality requires the electron density to follow that of the ions. Additional electrons must therefore fill the region that is not accessible from upstream.

Second, the plateau is only an approximation. For 2018/01/08, MMS shows that this region is populated, with a mean phase-space density close to that of the plateau (87\%). However, the measured phase-space density is not constant in this region.

Third, a good agreement on \(\Delta S_e\) would not prove that the region is filled as in the model. For 2018/01/08, a Maxwellian with the measured density and temperature has nearly the same entropy as the measured distribution. \(\Delta S_e\) therefore depends mainly on the density and temperature, and gives little information on how the region is filled.

Fourth, the model does not include wave--particle interactions or the spatial structure of the shock.

Finally, the numerical effects are small. Without the plateau, averaging the upstream distributions changes \(\Delta S_e\) by only about 0.01\(\,k_B\), and the choice of the lowest energy channel changes the largest decrease by up to 0.07\(\,k_B\). This decrease remains smaller than the measured one.
\end{revenv}

\section*{Open Research Section}
\sloppy
\begin{revenv}
MMS Level-2 data are available from the MMS Science Data Center (\url{https://lasp.colorado.edu/mms/sdc/public/}) and from NASA CDAWeb (\url{https://cdaweb.gsfc.nasa.gov/}). The main data sets are the magnetic field from FGM \citep{mms1_burst_fgm_2022,mms1_fast_fgm_2022,mms3_fast_fgm_2022,mms4_burst_fgm_2022} and the electron distributions and moments from FPI \citep{mms1_burst_moms_2022,mms1_fast_moms_2022,mms1_burst_dist_2022,mms1_fast_dist_2022,mms3_fast_moms_2022,mms3_fast_dist_2022,mms4_burst_moms_2022,mms4_burst_dist_2022}, for the spacecraft and modes used here. The identifiers and DOIs for all spacecraft and products are listed in Table~S5 of the Supporting Information. Wind data are available from CDAWeb: SWE proton moments (WI\_H1\_SWE) \citep{ogilvie_wind_h1_2021}, SWE electron moments (WI\_H5\_SWE) \citep{ogilvie_wind_h5_2021}, MFI magnetic field (WI\_H2\_MFI) \citep{koval_wind_2021}, and 3DP electron pitch-angle distributions (WI\_ELPD\_3DP) \citep{lin_wind_elpd_2021}, used only to search for foreshock electrons. OMNI 1-min data \citep{papitashvili_omni_2020,king_solar_2005} were also used. Most IP shocks were selected from the IPShocks database \citep{kilpua_ipshocks_2026}. The entropy variations of 22 bow shocks are taken from \citeA{lindberg_electron_2022}. The MMS and Wind data were processed with IDL 9.1.0, using routines written by the authors, SPEDAS 6.1 \citep{angelopoulos_space_2019}, and the Coyote IDL library (\url{http://www.idlcoyote.com/}). The four-spacecraft timing, the search for foreshock electrons, the analysis of the 33 bow-shock crossings, the statistics, and Figures~3 and~4 were made with Python 3, using the NumPy, SciPy, Matplotlib, and cdflib packages. The analysis codes, the electron transmission model, and the derived quantities for all events are available on Zenodo under a CC-BY 4.0 license \citep{colomban_codes_2026}.
\end{revenv}

\section*{Acknowledgement}
The authors thank the entire MMS and Wind teams for providing excellent data.
The authors acknowledge support from the International Space Science Institute (ISSI) in Bern through International Team project N23-575.
L.C., V.K., K.-E.C., and O.V.A. were supported by NASA grants 80NSSC20K0697, 80NSSC21K1770, 80NSSC20K0218, 80NSSC22K0433, and 80NSSC22K0522.
V.K. acknowledges funding from CNES.
V.R. was supported by NASA grant 80NSSC21K1680.
I.C.J. acknowledges funding from the Research Council of Finland under the X-Scale project, grant No.~371569, and from the European Union's Horizon 2020 programme under grant agreement No.~101134999 (SOLER).
\fussy

\section*{Use of Artificial Intelligence Tools}

\rev{OpenAI ChatGPT and Anthropic Claude were used to assist with drafting and editing the text and the response to the reviewers, with code development and debugging, and with verification calculations, statistical analyses, and figure preparation. The authors reviewed the results and take full responsibility for the content of the manuscript.}

\section*{Conflict of Interest declaration}
The authors declare that there are no conflicts of interest for this manuscript

\end{document}